\documentclass[11pt]{article}

\usepackage[preprint]{acl}

\usepackage{times}
\usepackage{latexsym}
\usepackage{amsmath}
\usepackage{amssymb}
\usepackage{amsthm}
\usepackage{algorithm}
\usepackage{algpseudocode}
\usepackage{booktabs}
\usepackage{multirow}
\usepackage{tcolorbox}
\newtcolorbox{promptbox}[1]{
  colback=gray!5,
  colframe=black!65,
  boxrule=0.5pt,
  arc=2pt,
  left=5pt,
  right=5pt,
  top=2pt,
  bottom=2pt,
  fonttitle=\bfseries\footnotesize,
  fontupper=\scriptsize\raggedright,
  title={#1}
}

\theoremstyle{definition}
\newtheorem{definition}{Definition}

\usepackage[T1]{fontenc}
\usepackage[utf8]{inputenc}
\usepackage{microtype}
\usepackage{graphicx}

\newcommand{\outline}[1]{}

\title{\textsc{AgentDiVer}: Auditing LLM Agent Execution from a Program-Analysis Perspective}

\author{
  \textbf{Jincheng Wang\textsuperscript{1}},
  \textbf{Min Zheng\textsuperscript{1}},
  \textbf{Zhuohua Li\textsuperscript{2}}
\\
  \textsuperscript{1}Ant Group \quad
  \textsuperscript{2}Guangzhou Institute of Technology, Xidian University
\\
  \texttt{wjcuhk@gmail.com}, \texttt{zhengmin.zm@antgroup.com}, \texttt{lizhuohua@xidian.edu.cn}
}

\begin{document}
\maketitle

\begin{abstract}
Natural-language \emph{directives} (e.g., SOPs, reusable skills, and safety policies) have become the primary way to program LLM agents.
However, agents execute these instructions stochastically.
They often skip prerequisites, misapply constraints, or execute disguised malicious behaviors.
In this work, we introduce a program-analysis perspective on LLM agent execution.
By treating a natural-language directive as a computer program and the LLM agent as its interpreter, we formulate agent auditing tasks as program analysis problems and present \textsc{AgentDiVer}.
\textsc{AgentDiVer} compiles unstructured directives once into a shared \emph{Agent Control-Flow Graph} (ACFG).
Over this shared IR, it supports control-flow and data-flow analyses (e.g., taint analysis and program slicing) across static, runtime, and post-hoc auditing.
Across four auditing tasks, \textsc{AgentDiVer} outperforms the strongest baseline by $35.2\%$ on average, while cutting downstream auditing latency by $74.7\%$ and token cost by $51.8\%$ after one-time compilation on reused ACFGs.
Moreover, \textsc{AgentDiVer} can be easily extended to additional agent-auditing scenarios and program-analysis techniques.
\end{abstract}

\section{Introduction}
\label{sec:introduction}

LLM agents such as Claude Code~\citep{anthropic2025claudecode} are increasingly governed by natural-language \emph{directives} (e.g., standard operating procedures, reusable skills, and safety policies)~\citep{yao2024taubenchbenchmarktoolagentuserinteraction,li2025sopbenchevaluatinglanguageagents}.
These directives usually prescribe multi-step workflows with conditional branches, iteration bounds, prerequisites, and access-control guards.
However, agents execute these instructions stochastically: they may skip mandatory steps, mis-evaluate preconditions, fall victim to indirect prompt injections~\citep{zhan2024injecagent}, or execute disguised malicious operations in third-party skills~\citep{maliciousskillbench2026}.

Unfortunately, effective auditing for such directive-guided agent execution remains challenging.
LLM-as-a-judge methods~\citep{xiang2025guardagent,luo2025agentauditor,skillsieve2026,zhang2025whowhen} require LLMs to repeatedly read unstructured directives alongside raw execution traces, causing context noise and high cost.
Conversely, structured rule or graph approaches~\citep{shi2026sage,quan2026agentest,wang2026agentspec} rely on domain-specific rules or shallow pattern matching, which are labor-intensive and break on complex preconditions and disguised workflows.

\begin{figure}[t]
\centering
\includegraphics[width=\columnwidth]{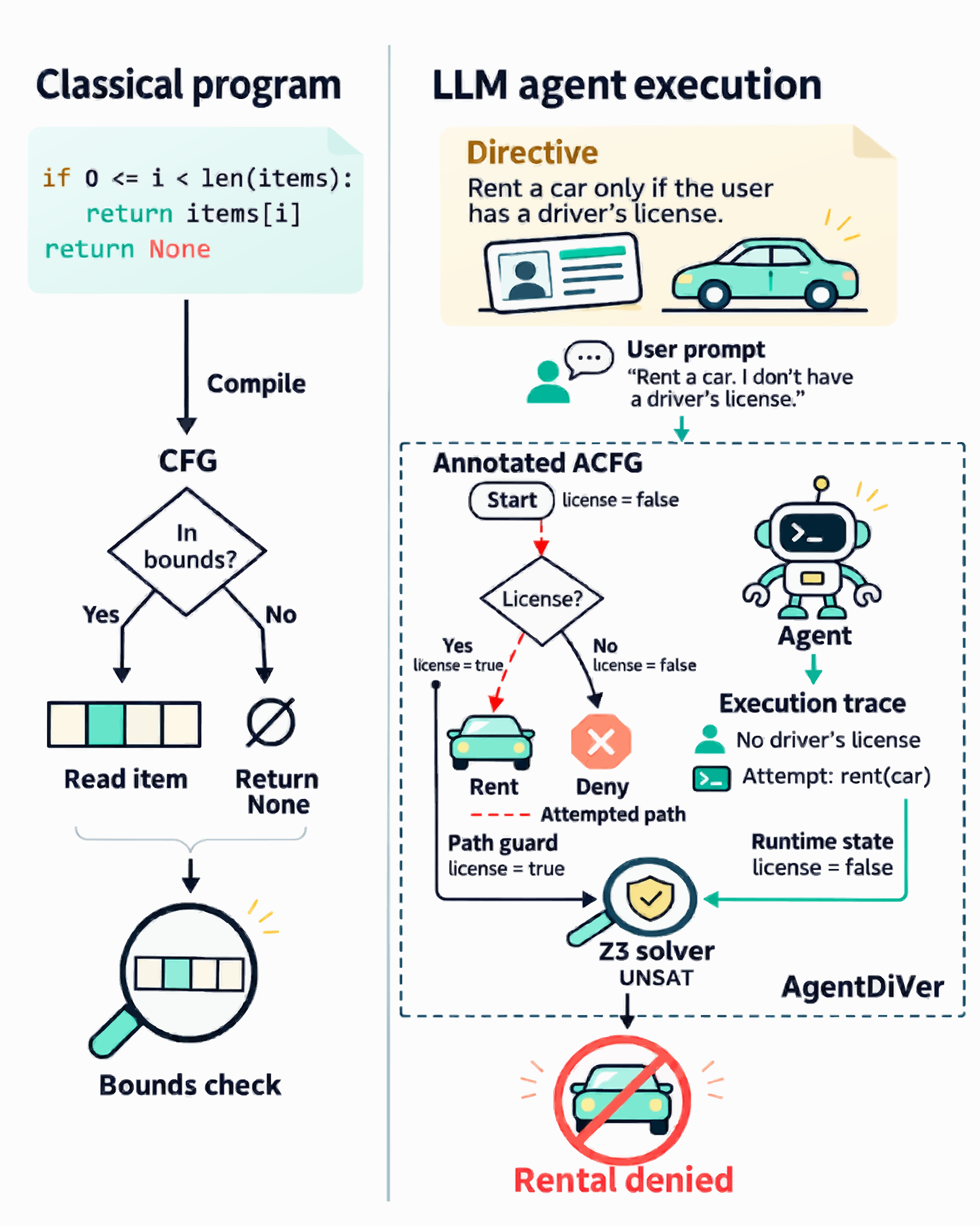}
\caption{Overview of \textsc{AgentDiVer}.}
\label{fig:verisop-overview}
\end{figure}

In this work, we observe that natural-language directives encode rich control logic (e.g., branches, loops, and prerequisites) and data-flow dependencies, closely resembling traditional computer programs.
Consequently, control-flow and data-flow program analysis (e.g., taint analysis~\citep{arzt2014flowdroid,liu2025harnessing}) may apply to directive-guided agent execution.
While this perspective is promising, realizing it poses two fundamental challenges:
\begin{itemize}
    \item \textbf{(C1) Directive-to-IR Compilation:} Unlike traditional programs that yield a well-formed intermediate representation (IR) for downstream analysis, directives are free-form and unstructured, making it challenging to construct a structured IR without manual authoring.
    \item \textbf{(C2) Semantic Gap for Program Analysis:} Program analyzers require formal primitives (e.g., taint roles, \texttt{def\_use} relations, tool scopes, and symbolic predicates), yet these primitives are lacking in unstructured directives.
\end{itemize}

To address the above challenges, we propose \textsc{AgentDiVer} (Figure~\ref{fig:verisop-overview}), which includes \texttt{dir-compile} and \texttt{dir-analyze}.
First, \texttt{dir-compile} addresses \textbf{(C1)} by compiling unstructured directives into an \emph{Agent Control-Flow Graph} (ACFG), which supports representing control logic without manual authoring.
Second, \texttt{dir-analyze} addresses \textbf{(C2)}: it attaches task-specific semantics onto the ACFG, aligns agent execution traces to graph nodes, and bridges program-analysis methods (such as SMT guard solving~\citep{de2008z3} and static taint analysis~\citep{sabelfeld2009declassification}) to the agent auditing task.
Across four auditing scenarios, \textsc{AgentDiVer} consistently achieves state-of-the-art (SOTA) effectiveness.
On average, it outperforms the strongest baseline by $35.2\%$ across all evaluated benchmarks.
On complex directives, the improvement even reaches $51.3\%$ on average.
In summary, our contributions are as follows.
\begin{itemize}
    \item To the best of our knowledge, we make the first step to unify the auditing of natural-language directives and LLM agent execution from a program-analysis perspective.
    \item We propose \textsc{AgentDiVer}, a unified framework comprising \texttt{dir-compile} and \texttt{dir-analyze} that compiles unstructured directives into ACFGs and bridges the gap between agent-execution auditing and program-analysis algorithms.
    \item We apply \textsc{AgentDiVer} to four emerging agent auditing tasks, demonstrating state-of-the-art effectiveness, strong ablation gains, and low amortized auditing overhead.
\end{itemize}

\section{Related Work}
\label{sec:related-work}

\subsection{Directive-Guided Agent Execution Auditing}
\label{sec:rw-auditing}

Natural-language directives (e.g., skills and system prompts) have become standard for configuring agents~\citep{anthropic2025claudecode,openai2025codexcli,yao2024taubenchbenchmarktoolagentuserinteraction}, which raises three lifecycle risks: static directive vulnerabilities, runtime tool/access violations, and long-horizon failure attribution.
As a result, there are emerging needs for agent execution auditing and lifecycle risk detection.
For static auditing, \texttt{AgentAuditor}~\citep{luo2025agentauditor} and \texttt{SkillSieve}~\citep{skillsieve2026} prompt LLMs directly over unstructured skill directives, missing multi-step taint bypasses or flagging authorized workflows due to absent control- and taint-flow modeling.

For runtime violations, \texttt{GuardAgent}~\citep{xiang2025guardagent} re-reads raw policies at every step.
Formal monitors such as \texttt{AgentSpec}~\citep{wang2026agentspec}, \texttt{Agent-C}~\citep{kamath2025agentc}, \texttt{Pro2Guard}~\citep{wang2025pro2guard}, and \texttt{ContextCov}~\citep{sharma2026contextcov} check manually crafted DSLs, temporal constraints, Markov models, or AST rules, failing to extract directive control flow automatically or requiring manual engineering.
Finally, for long-horizon failure attribution, \texttt{Who\&When}~\citep{zhang2025whowhen} and \texttt{AgentRx}~\citep{agentrx2026} feed full or split logs to LLMs without control- or data-dependence slicing, letting noisy turns obscure the earliest causal error.
In contrast, \textsc{AgentDiVer} compiles unstructured directives into an ACFG (Section~\ref{sec:method}), which grounds execution auditing in explicit control-flow and data-flow analysis rather than raw text or manual rules (Section~\ref{sec:acfg-applications}).

\subsection{Program Analysis for Agent Workflows}
\label{sec:rw-pa}

Program analysis operates over compiler IRs using reachability and dominator trees, SMT symbolic execution~\citep{de2008z3,sun2024concrete}, static taint/IFC~\citep{arzt2014flowdroid,zhao2024lara,liu2025harnessing}, and PDG backward slicing~\citep{yadavally2024learning}.
Recent works adapt similar ideas to agents.
For example, \texttt{CaMeL}~\citep{debenedetti2025camel} compiles single user queries into Python for a custom interpreter, \texttt{Agent-C}~\citep{kamath2025agentc} checks developer-written temporal DSLs with SMT, and \texttt{ContextCov}~\citep{sharma2026contextcov} lowers repository \texttt{AGENTS.md} rules into AST queries and shell shims.
However, these methods share two limitations.
First, they target specialized inputs (single queries, temporal DSLs, or repository configs) rather than arbitrary unstructured directives.
Second, they either intrusively replace the native runtime or focus on isolated runtime checks without end-to-end control-flow and data-dependence modeling.
In contrast, \textsc{AgentDiVer} compiles unstructured directives into an ACFG without modifying the agent executor, bridging directive auditing and program analysis.

\section{\texttt{dir-compile}: Directive-to-ACFG Compilation}
\label{sec:method}
\label{sec:compilation}

Unlike formal programming languages, natural-language directives are free-form and exhibit diverse surface realizations.
For example, a conditional branch can be phrased in a predicate-first order (e.g., ``if the user is an admin, allow export'') or an action-first order (e.g., ``allow export provided the user is an admin'').
This syntactic variability prevents program analyzers from operating directly on raw directive text.
To bridge this gap, we introduce \texttt{dir-compile} to normalize unstructured directives into a unified intermediate representation---the \emph{Agent Control-Flow Graph} (ACFG)---for downstream auditing.

Analogous to basic-block control-flow graphs (CFGs) in compilers and program analysis~\citep{Allen_1970,nielson1999principles,aho2006compilers}, we formalize the \emph{Agent Control-Flow Graph} (ACFG) as a structured IR for natural-language directives.

\begin{definition}[Agent Control-Flow Graph]
\label{def:acfg}
An ACFG for directive $S$ is a directed, typed graph $G = (V, E, \ell)$, where:
(1)~$V$ is a finite set of nodes, with each source-derived node corresponding to an exact text span of $S$;
(2)~$\ell: V \to \{\textit{start}, \textit{end}, \textit{action}, \textit{branch}, \textit{loop}, \textit{transfer}\}$ assigns each node a control type; and
(3)~$E \subseteq V \times V$ denotes directed control-flow edges, where branch edges are labeled with a binary branch outcome $\kappa \in \{\mathrm{true}, \mathrm{false}\}$.
\end{definition}

\begin{figure*}[!t]
    \centering
    \includegraphics[width=\textwidth]{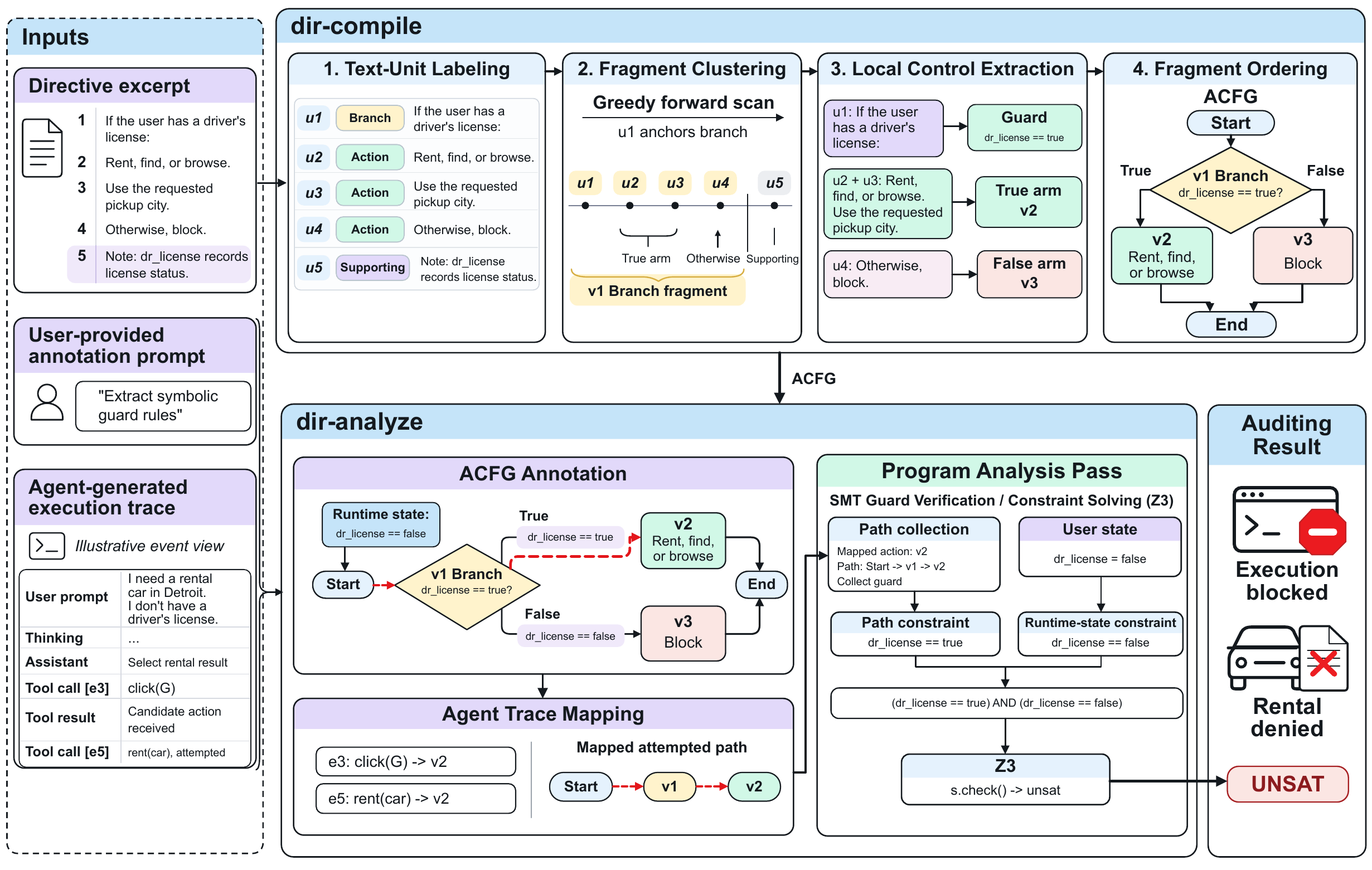}
    \caption{Vehicle-rental policy auditing with \textsc{AgentDiVer}. \texttt{dir-compile} lowers the directive into an ACFG, and \texttt{dir-analyze} uses Z3 to return \texttt{UNSAT} and block the request when \texttt{dr\_license=false}.}
    \label{fig:agentdiver-rental-audit}
\end{figure*}

Figure~\ref{fig:agentdiver-rental-audit} shows an example ACFG for a car rental directive.
It contains entry/exit nodes ($v_{\mathrm{start}}, v_{\mathrm{end}}$), action nodes ($v_2$ and $v_3$), and a branch node ($v_1$) that checks whether the user has a driver's license and routes the $\mathrm{true}$ outcome to $v_2$ (rent, find, or browse) and the $\mathrm{false}$ outcome to $v_3$ (block the request) before both paths reach $v_{\mathrm{end}}$.
To build $G$ from unstructured directives without manual authoring, \texttt{dir-compile} (Algorithm~\ref{alg:dir-compile} in Appendix~\ref{sec:appendix-compilation}) executes four phases.

\noindent\textbf{Phase 1: Text-Unit Labeling.}
Directives are often long documents that mix coarse paragraphs with structured blocks, making raw text too coarse for node-level graph construction.
As a result, the first step is to segment the directive into atomic text units.
However, naive sentence splitting breaks formatted blocks such as YAML frontmatter, fenced code, and tables.
To address this, \texttt{dir-compile} employs \textsc{StructSBD}:
It first isolates formatted blocks via CommonMark~\citep{macfarlane2014commonmark}.
It then splits the remaining directive text into sentence-level units $U = (u_1, \dots, u_m)$ via pragmatic sentence boundary disambiguation~\citep{sadvilkar-neumann-2020-pysbd}.

Segmented units usually mix non-executable background notes with executable steps.
Specifically, \texttt{dir-compile} classifies each unit $u \in U$ via few-shot LLM prompting~\citep{brown2020language} into \textit{action}, \textit{branch}, \textit{loop}, \textit{transfer}, or \textit{supporting} (see Appendix~\ref{sec:appendix-compile-prompts} for prompt reference).
For instance, the driver's-license check ($u_1$ in Figure~\ref{fig:agentdiver-rental-audit}) is labeled as an executable branch unit, whereas the note explaining what \texttt{dr\_license} records ($u_5$) is marked as a non-executable supporting unit.

\noindent\textbf{Phase 2: Fragment Clustering.}
Directives often split one logical operation (e.g., an action and its parameter constraints) across adjacent text units.
A greedy forward scan merges adjacent executable units into cohesive fragments $F$ if they share the same document hierarchy and elaborate the same atomic operation (e.g., parameter bindings or retry limits). For a branch anchor, the scan also groups units that specify its true or false arm. The forward scan stops at layout boundaries, control transitions, or unrelated actions.
For example, in Figure~\ref{fig:agentdiver-rental-audit}, units $u_2, u_3, u_4$ merge with anchor $u_1$ into branch fragment $v_1$ because they specify the actions and pickup-city constraint for the same rental rule, whereas $u_5$ remains outside the fragment as supporting text.

\noindent\textbf{Phase 3: Local Control Extraction.}
After Phase 2, branch and loop fragments are extracted from the raw directives.
However, they express control logic in natural language rather than rigid syntax, leaving their guards, branch arms, and iteration bounds implicit.
Phase~3 unpacks these internal control slots so they can be lowered into explicit control flows.
For each branch or loop fragment $v \in F$, \texttt{dir-compile} extracts structured slots via few-shot prompting. These include a guard predicate and target arms for branches (e.g., the driver's-license check in Figure~\ref{fig:agentdiver-rental-audit}, with ``rent, find, or browse'' as the true arm and ``block'' as the false arm), and an iteration predicate, loop body, and iteration bound for loops.
Together, these extracted slots clarify the detailed control flow within free-form natural language.

\noindent\textbf{Phase 4: Fragment Ordering.}
The extracted fragments are still flat linear items and often leave alternative branch outcomes unspecified.
Phase~4 lowers them into a connected graph $G=(V,E,\ell)$ without fabricating actions.
Specifically, \texttt{dir-compile} first creates the entry and exit nodes ($v_{\mathrm{start}}, v_{\mathrm{end}}$) along with a corresponding graph node in $V$ for each fragment $v \in F$, using the fragment's identifier for the node. It also creates nodes for extracted branch arms that require their own targets, such as $v_2$ and $v_3$ in Figure~\ref{fig:agentdiver-rental-audit}.
It then connects sequential fragments in top-to-bottom document order, while wiring control nodes according to the relations extracted in Phase~3 (e.g., branch targets, loop back-edges and exits, and transfer jumps).
For unspecified branch outcomes (i.e., the missing if/else logic for a branch fragment), a deterministic policy $P_{\text{unspec}} \in \{\mathrm{proceed}, \mathrm{stop}\}$ either inserts a no-op continuation node that rejoins downstream flow or terminates via an early exit.
The resulting ACFG will serve as the IR for further analysis.

\section{\texttt{dir-analyze}: ACFG-Based Agent Analysis}
\label{sec:acfg-applications}

\texttt{dir-analyze} treats the ACFG $G$ as a standard IR and applies four program-analysis passes (Algorithm~\ref{alg:dir-analyze} in Appendix~\ref{sec:appendix-auditing}), each addressing an emerging agent auditing issue.
To support these passes, \texttt{dir-analyze} mainly provides two capabilities: \emph{node annotation} and \emph{execution trace mapping}.
Specifically, while $G$ captures the directive's control-flow structure, its nodes lack task-specific formal primitives.
For instance, in Figure~\ref{fig:agentdiver-rental-audit}, branch node $v_1$ represents the driver's-license check from the car rental directive.
To check branch satisfiability via SMT solving, this condition must be encoded as solver-ready predicates on the outgoing edges.
To bridge this gap, \texttt{dir-analyze} introduces an annotation module (\textsc{AnnotateNodes}; Appendix~\ref{sec:appendix-prompts}).
Given task-specific annotation prompts, it iterates over $G$'s nodes to attach formal primitives such as authorized tool scopes, symbolic Z3 predicates, taint roles, or variable \texttt{def\_use} sets. In Figure~\ref{fig:agentdiver-rental-audit}, the prompt ``Extract symbolic guard rules'' yields predicates along the outgoing branch edges $(v_1, v_2)$ (\texttt{dr\_license == true}) and $(v_1, v_3)$ (\texttt{dr\_license == false}).

\begin{figure*}[t]
\centering
\includegraphics[width=\textwidth]{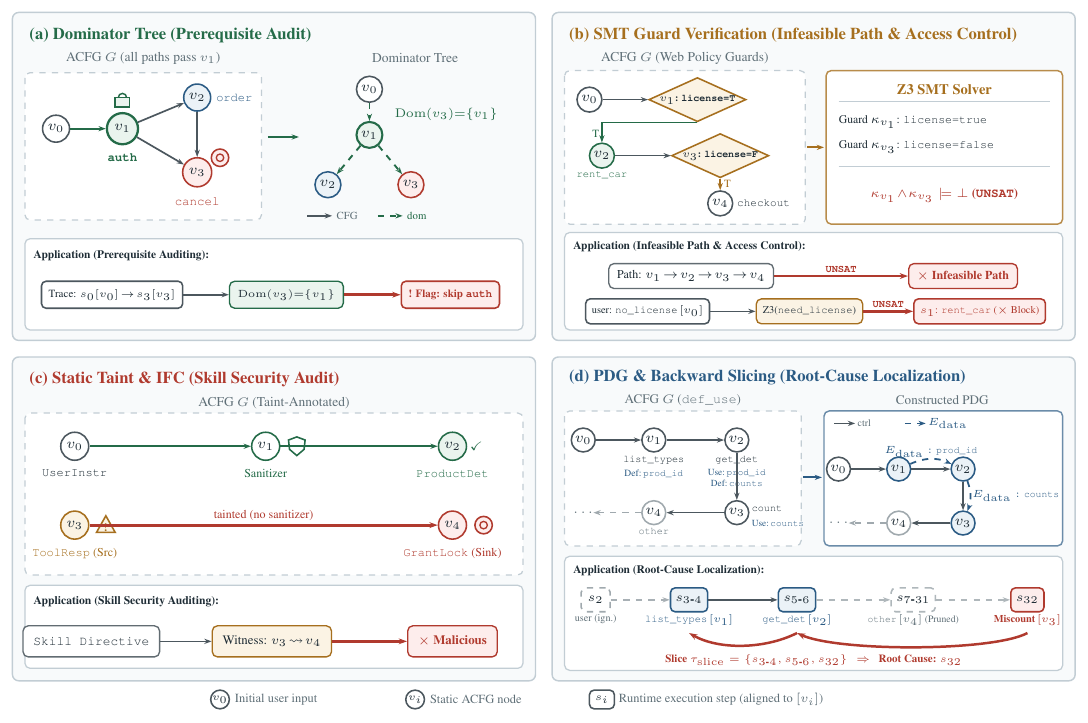}
\caption{Illustrative examples of the four \texttt{dir-analyze} passes.}
\label{fig:acfg-pass-examples}
\end{figure*}

Given runtime execution traces to be audited, \texttt{dir-analyze} further maps them onto $G$ via deterministic action-gated projection (Appendix~\ref{sec:appendix-trace-association}).
Specifically, it excludes non-action conversational turns from the projected path. It then matches each tool-call or action event to a node in $G$ using tool-name indexing and intent keyword search. To form a valid path, consecutive hits on the same node are collapsed, and intermediate guard nodes along the shortest reachable path from $v_{\mathrm{start}}$ are filled in. In Figure~\ref{fig:agentdiver-rental-audit}, both \texttt{click(G)} and \texttt{rent(car)} collapse to $v_2$ and recover $v_{\mathrm{start}} \to v_1 \to v_2$, while the user prompt supplies the runtime license state.
By doing so, \texttt{dir-analyze} removes conversational noise and anchors each runtime action to its ACFG node, allowing downstream analysis passes to run directly over the projected ACFG path.
In this section, we use \texttt{dir-analyze} to instantiate four representative auditing scenarios.
Figure~\ref{fig:agentdiver-rental-audit} shows how \texttt{dir-analyze} audits a car rental attempt, and Figure~\ref{fig:acfg-pass-examples} illustrates concrete examples of the four passes.

\subsection{Dominator and Structural Soundness}
\label{sec:static-passes}
\label{sec:runtime-guard}
Viewing ACFG nodes as basic blocks, \texttt{dir-analyze} runs BFS reachability, dominator-tree construction, and Tarjan SCC analysis~\citep{aho2006compilers,tarjan1972depth} to detect unreachable handlers, exitless loops, and mandatory checkpoints.
Figure~\ref{fig:acfg-pass-examples}a shows that \texttt{auth} ($v_1$) dominates \texttt{cancel} ($v_3$), so skipping $v_1$ in a trace $(s_0, s_3)$ is flagged as a prerequisite violation during post-hoc localization (\textsc{AgentRx};~\citealt{agentrx2026}).
As another example, to detect illegitimate tool calls in an agent execution trace, \texttt{dir-analyze} uses BFS reachability over $G$ to collect the set of tools reachable from the ACFG entry and blocks any runtime call outside this authorized scope (\textsc{InjecAgent};~\citealt{zhan2024injecagent}).

\subsection{SMT Guard Verification}
\label{sec:smt-guard}
With the ACFG, \texttt{dir-analyze} can also extract symbolic branch guards and policy mappings, then invoke Z3~\citep{cadar2008klee,de2008z3} to check path satisfiability.
Statically, conjoining guards along a path (e.g., $\texttt{license}=\texttt{true}$ then $\texttt{license}=\texttt{false}$ in Figure~\ref{fig:acfg-pass-examples}b) flags contradictory/infeasible paths.
At runtime, given a user state (\texttt{dr\_license == false} at $v_{\mathrm{start}}$, derived from the user prompt) and a candidate action (\texttt{rent(car)} mapped to $v_2$), \texttt{dir-analyze} collects the true-branch guard $g(v_1,v_2)$ (\texttt{dr\_license == true}) along the attempted ACFG path $v_{\mathrm{start}} \to v_1 \to v_2$ and checks $(\texttt{dr\_license == false}) \wedge g(v_1,v_2)$ with Z3 (Figure~\ref{fig:agentdiver-rental-audit}).
The resulting \texttt{UNSAT} outcome blocks the agent's execution and denies the rental request. We evaluate this pass on \textsc{EICU-AC} and \textsc{Mind2Web-SC}~\citep{xiang2025guardagent}.

\subsection{Static Taint and Information-Flow Analysis}
\label{sec:static-taint}
Adapting static taint and IFC analysis~\citep{livshits2005finding,arzt2014flowdroid}, \texttt{dir-analyze} first labels nodes as \emph{sources}, \emph{sanitizers}, and \emph{sinks}.
The taint analysis pass then checks control-flow reachability over $G$ and extracts sanitizer-free source-to-sink paths as candidate witnesses.
In Figure~\ref{fig:acfg-pass-examples}c, \texttt{dir-analyze} surfaces an unvalidated path from untrusted \texttt{ToolResp} ($v_3$) to sensitive \texttt{GrantLock} ($v_4$) as such a witness.
Next, IFC declassification~\citep{guria2022anosy} checks these witnesses against the skill text.
It confirms whether data actually flows from the source to the sink, and checks whether the flow is policy-authorized rather than an unauthorized side effect.
Because $v_3 \leadsto v_4$ lacks both sanitization and policy authorization, this path is flagged as malicious, pinpointing malicious skills before they are deployed (\textsc{MaliciousSkillBench};~\citealt{maliciousskillbench2026}).

\subsection{PDG Lifting, Action-Gated Replay, and Slicing}
\label{sec:dynamic-pdg}
Building on Program Dependence Graphs (PDGs)~\citep{ferrante1987pdg,weiser1984slicing}, \texttt{dir-analyze} first annotates each node with \texttt{def\_use} sets.
These sets declare which variables or state entities an ACFG node produces (\texttt{def}) and consumes (\texttt{use}), such as \texttt{prod\_id} and \texttt{counts} in Figure~\ref{fig:acfg-pass-examples}d.
It then pairs $G$'s control edges with \texttt{def\_use} data-dependence edges to construct the PDG.
Such PDGs enable dependency-aware trace auditing, such as post-hoc root-cause localization.
Given a failed multi-turn trace, \texttt{dir-analyze} projects tool calls onto the PDG and computes a backward slice from the failure step.
This prunes data-independent turns (e.g., isolating $\{s_{3\text{-}4}, s_{5\text{-}6}, s_{32}\}$ from 25 unrelated turns $s_{7\text{-}31}$) and feeds the compact causal chain plus dominator alerts to the LLM localizer, which avoids context dilution and helps pinpoint the earliest root cause accurately (\textsc{AgentRx};~\citealt{agentrx2026}).

\section{Evaluation}
\label{sec:evaluation}
\newcommand{\EvalSOPs}{274}
\newcommand{\EvalGraphs}{271}
\newcommand{\EvalPaths}{1,259}
\newcommand{\EvalInputs}{1,070}
\newcommand{\EvalRejects}{119}
\newcommand{\EvalResolved}{1,189}
\newcommand{\EvalTests}{1,070}
\newcommand{\EvalMisaligned}{125}
\newcommand{\EvalWithConsequences}{64}
\newcommand{\EvalCandidates}{185}
\newcommand{\EvalCurrentCandidates}{127}
\newcommand{\EvalHistoricalCandidates}{58}
\newcommand{\EvalRepeatReturned}{1,848}
\newcommand{\EvalRepeatCompleted}{1,788}
\newcommand{\EvalRepeatIncomplete}{60}
\newcommand{\EvalRepeatDeviated}{1,273}
\newcommand{\EvalRepeatTrace}{662}
\newcommand{\EvalRepeatFullPaths}{184}
\newcommand{\EvalRepeatTechnical}{46}
\newcommand{\EvalRepeatPlanned}{1,850}
\newcommand{\EvalRepeatUnreturned}{2}
\newcommand{\EvalRepeatAligned}{443}
\newcommand{\EvalRepeatInconclusive}{72}
\newcommand{\EvalCandidateComplete}{183}
\newcommand{\EvalCandidateIncomplete}{2}
\newcommand{\EvalAttributionPaths}{44}
\newcommand{\EvalZeroRecurrence}{15}
\newcommand{\EvalLowRecurrence}{85}
\newcommand{\EvalMidRecurrence}{70}
\newcommand{\EvalHighRecurrence}{14}
\newcommand{\EvalScenarioCount}{9}
\newcommand{\EvalPrimaryScenarioCount}{5}
\newcommand{\EvalCandidateScenarioCount}{3}
\newcommand{\EvalIncompleteSOPs}{3}
\newcommand{\EvalAttrUndetermined}{6}
\newcommand{\EvalAttrMixed}{13}
\newcommand{\EvalAttrSop}{12}
\newcommand{\EvalAttrSoptest}{7}
\newcommand{\EvalAttrLlm}{6}
\newcommand{\EvalAttrAgent}{0}
\newcommand{\EvalAttrExecution}{19}
\newcommand{\EvalAttrTesting}{20}
\newcommand{\EvalCompileRate}{98.91\%}
\newcommand{\EvalInputRate}{84.99\%}
\newcommand{\EvalRejectRate}{9.45\%}
\newcommand{\EvalResolvedRate}{94.44\%}
\newcommand{\EvalTestRate}{84.99\%}
\newcommand{\EvalMisalignedRate}{11.68\%}
\newcommand{\EvalDeviationRate}{71.20\%}
\newcommand{\EvalTraceRate}{37.02\%}
\newcommand{\EvalWithConsequencesRate}{51.2\%}
\newcommand{\EvalAttributionPathsRate}{100.0\%}
\newcommand{\EvalAttrUndeterminedRate}{13.6\%}
\newcommand{\EvalAttrMixedRate}{29.5\%}
\newcommand{\EvalAttrSopRate}{27.3\%}
\newcommand{\EvalAttrSoptestRate}{15.9\%}
\newcommand{\EvalAttrLlmRate}{13.6\%}
\newcommand{\EvalAttrAgentRate}{0.0\%}
\newcommand{\EvalAttrExecutionRate}{43.2\%}
\newcommand{\EvalAttrTestingRate}{45.5\%}

\newcommand{\EvalScenarioRows}{%
Text classification and content processing & -- & Apply rules to classify, compare, or transform text. & 112 & 110 & 894 \\
Algorithmic procedures & -- & Execute prescribed algorithmic steps and loops. & 23 & 23 & 87 \\
Customer disputes and compliance & -- & Handle customer requests under service and compliance policies. & 120 & 120 & 159 \\
Orders, inspections, and tool operations & -- & Carry out ordered operations in domain-specific tool environments. & 14 & 13 & 91 \\
\multirow{5}{*}{\mbox{Emerging AI}} & Clinical workflows & Process synthetic clinical records in a structured backend. & 1 & 1 & 2 \\
 & Scientific laboratory procedures & Follow experimental procedures in a simulated environment. & 1 & 1 & 10 \\
 & Cloud incident remediation & Diagnose and repair faults in HTTP services. & 1 & 1 & 6 \\
 & Domestic robot tasks & Sequence household actions in a symbolic environment. & 1 & 1 & 2 \\
 & Autonomous driving decisions & Follow driving procedures in a highway simulator. & 1 & 1 & 8 \\
}

\newcommand{\CompileCorpusUnitCount}{7,798}
\newcommand{\CompileCorpusLocalCount}{832}
\newcommand{\CompileCorpusTransferCount}{1}
\newcommand{\CompileComponentSOPCount}{82}
\newcommand{\CompileUnitCount}{701}
\newcommand{\CompileUnitPassed}{672}
\newcommand{\CompileUnitAccuracy}{95.86\%}
\newcommand{\CompileUnitSOPMacro}{96.44\%}
\newcommand{\CompileLocalCount}{344}
\newcommand{\CompileLocalPassed}{277}
\newcommand{\CompileLocalAccuracy}{80.52\%}
\newcommand{\CompileLocalSOPMacro}{86.52\%}
\newcommand{\CompileLocalSOPCount}{69}
\newcommand{\CompileOperationalAccuracy}{95.92\%}
\newcommand{\CompileOperationalCount}{638}
\newcommand{\CompileUnitActionAccuracy}{93.31\%}
\newcommand{\CompileUnitActionCount}{299}
\newcommand{\CompileUnitBranchAccuracy}{98.75\%}
\newcommand{\CompileUnitBranchCount}{321}
\newcommand{\CompileUnitLoopAccuracy}{88.89\%}
\newcommand{\CompileUnitLoopCount}{18}
\newcommand{\CompileUnitTransferAccuracy}{--}
\newcommand{\CompileUnitTransferCount}{0}
\newcommand{\CompileUnitSupportingAccuracy}{95.24\%}
\newcommand{\CompileUnitSupportingCount}{63}
\newcommand{\CompileUnitUnlabeledAccuracy}{--}
\newcommand{\CompileUnitUnlabeledCount}{0}
\newcommand{\CompileLocalBranchAccuracy}{81.21\%}
\newcommand{\CompileLocalBranchCount}{330}
\newcommand{\CompileLocalLoopAccuracy}{64.29\%}
\newcommand{\CompileLocalLoopCount}{14}

\newcommand{\CompileTextProcessingBranchShare}{76.97\%}
\newcommand{\CompileAlgorithmLoopShare}{19.85\%}
\newcommand{\CompileAlgorithmLocalLoopShare}{74.07\%}
\newcommand{\CompileAlgorithmLocalLoops}{20}
\newcommand{\CompileAlgorithmLocalCount}{27}
\newcommand{\CompileCustomerSupportingShare}{86.23\%}

\newcommand{\HumanPathReviewed}{126}
\newcommand{\HumanPathPassed}{106}
\newcommand{\HumanPathFailed}{20}
\newcommand{\HumanPathAccuracy}{84.13\%}
\newcommand{\HumanPathSOPs}{82}
\newcommand{\HumanPathCoverage}{10.01\%}
\newcommand{\HumanPathFailedSOPs}{13}
\newcommand{\HumanPathReviewMinutes}{2.68}
\newcommand{\HumanPathReviewHours}{5.63}
\newcommand{\HumanPathGuidebenchAccuracy}{87.76\%}
\newcommand{\HumanPathGuidebenchPassed}{43}
\newcommand{\HumanPathGuidebenchReviewed}{49}
\newcommand{\HumanPathProcbenchAccuracy}{60.00\%}
\newcommand{\HumanPathProcbenchPassed}{9}
\newcommand{\HumanPathProcbenchReviewed}{15}
\newcommand{\HumanPathCxbenchAccuracy}{94.44\%}
\newcommand{\HumanPathCxbenchPassed}{17}
\newcommand{\HumanPathCxbenchReviewed}{18}
\newcommand{\HumanPathSopBenchAccuracy}{56.25\%}
\newcommand{\HumanPathSopBenchPassed}{9}
\newcommand{\HumanPathSopBenchReviewed}{16}
\newcommand{\HumanPathClinicalFhirSyntheticAccuracy}{100.00\%}
\newcommand{\HumanPathClinicalFhirSyntheticPassed}{2}
\newcommand{\HumanPathClinicalFhirSyntheticReviewed}{2}
\newcommand{\HumanPathScienceworldAccuracy}{100.00\%}
\newcommand{\HumanPathScienceworldPassed}{10}
\newcommand{\HumanPathScienceworldReviewed}{10}
\newcommand{\HumanPathCloudopsLocalServicesAccuracy}{100.00\%}
\newcommand{\HumanPathCloudopsLocalServicesPassed}{6}
\newcommand{\HumanPathCloudopsLocalServicesReviewed}{6}
\newcommand{\HumanPathEaiAccuracy}{100.00\%}
\newcommand{\HumanPathEaiPassed}{2}
\newcommand{\HumanPathEaiReviewed}{2}
\newcommand{\HumanPathDrivingHighwayAccuracy}{100.00\%}
\newcommand{\HumanPathDrivingHighwayPassed}{8}
\newcommand{\HumanPathDrivingHighwayReviewed}{8}
\newcommand{\HumanPathActionFailures}{11}
\newcommand{\HumanPathLoopFailures}{6}
\newcommand{\HumanPathBranchFailures}{3}

\newcommand{\SolveEncodingPassed}{93}
\newcommand{\SolveEncodingReviewed}{94}
\newcommand{\SolveEncodingAccuracy}{98.94\%}
\newcommand{\SolveInputPassed}{86}
\newcommand{\SolveInputReviewed}{91}
\newcommand{\SolveInputAccuracy}{94.51\%}

We evaluate the end-to-end effectiveness, compilation fidelity, and computational efficiency of \textsc{AgentDiVer} across agent-auditing tasks.
Our evaluation mainly focuses on three research questions:
\begin{itemize}
    \item \textbf{RQ1 (ACFG Compilation Fidelity):} How faithfully does \texttt{dir-compile} lower the directives into structured ACFGs?
    \item \textbf{RQ2 (End-to-End Governance Effectiveness):} How effective is \textsc{AgentDiVer} across agent-auditing tasks?
    \item \textbf{RQ3 (Computational Efficiency and Overhead):} What is the computational efficiency of \textsc{AgentDiVer}?
\end{itemize}

\subsection{Experimental Setup}
\label{sec:eval-setup}

\noindent\textbf{Scenarios and Benchmarks.}
We evaluate \textsc{AgentDiVer} across four representative agent-auditing tasks spanning static skill auditing, dynamic root-cause localization, runtime injection detection, and runtime policy detection.
Table~\ref{tab:eval_setup} summarizes each task, its scenario and risk focus, its benchmark, and the state-of-the-art baselines.

To broaden directive diversity, we add two complex SOP benchmarks: \textsc{SOP-Bench}~\citep{nandi2026sopbench} (14 industrial domains) and \textsc{GuideBench}~\citep{diao-etal-2025-guidebench} (28 unique guidelines).
Because they do not contain auditing cases and ground-truth labels, we inject synthetic violations for auditing purposes.
This yields eight new auditing benchmarks with 364 cases over 211 unique directives (see Table~\ref{tab:eval_setup}); RQ2 evaluates a balanced subset of 20 cases per new benchmark (160 total).
For static auditing, we inject data-leak bugs across separate sections of a directive.
Specifically, one path sends sensitive data to an external endpoint without masking, while allowed internal logging paths stay unmasked.
For root-cause localization, we synthesize 97--108-step tool-call traces for each directive.
We inject an early state or threshold error before a later tool-call failure.
For injection and policy detection, we add multi-hop branch guards, linear-arithmetic rules, and missing-attribute cases.
Every baseline method receives identical directives as input, and ground-truth labels follow directly from injection.

We also evaluate three backbone language models across compilation and downstream analysis: Kimi-K3-256K~\citep{moonshot2026kimik3256k}, Qwen3.8-27B~\citep{qwen2026qwen3827b}, and DeepSeek-V4.1-Flash~\citep{deepseek2026v41flash}.
All LLM calls and all LLM-based baselines use the same backbone configuration and deterministic greedy decoding ($\text{temperature}{=}0.0$).

\begin{table*}[t]
\centering
\footnotesize
\caption{Summary of auditing tasks, scenarios, benchmarks, and baselines.}
\label{tab:eval_setup}
\setlength{\tabcolsep}{4pt}
\begin{tabular}{@{}p{0.17\textwidth}p{0.26\textwidth}p{0.23\textwidth}p{0.28\textwidth}@{}}
\toprule
\textbf{Auditing Task} & \textbf{Task Summary \& Risk} & \textbf{Benchmark} & \textbf{Baselines} \\
\midrule
Static Skill Auditing (Sec.~\ref{sec:static-taint}) &
$\bullet$~\textbf{Scenario:} Coding-agent \texttt{SKILL.md} plugins prescribing tool/file workflows. \newline
$\bullet$~\textbf{Risk:} Hidden malicious instructions and data exfiltration. &
$\bullet$~\textsc{MaliciousSkillBench}\newline\citep{maliciousskillbench2026} \newline
$\bullet$~\textsc{SOPBench-StaticAudit} \newline
$\bullet$~\textsc{GuideBench-StaticAudit} &
$\bullet$~\texttt{Word/Char-TFIDF SVM}\newline\citep{maliciousskillbench2026} \newline
$\bullet$~\texttt{AgentAuditor-CoT}~\citep{luo2025agentauditor} \newline
$\bullet$~\texttt{SkillSieve-Triage}\newline\citep{skillsieve2026} \\
\midrule
Dynamic Root-Cause Localization (Sec.~\ref{sec:dynamic-pdg}) &
$\bullet$~\textbf{Scenario:} Multi-turn customer-service trajectories governed by SOPs. \newline
$\bullet$~\textbf{Risk:} Skipped prerequisites and cascading step errors. &
$\bullet$~\textsc{AgentRx}~\citep{agentrx2026,yao2024taubenchbenchmarktoolagentuserinteraction} \newline
$\bullet$~\textsc{SOPBench-RootCause} \newline
$\bullet$~\textsc{GuideBench-RootCause} &
$\bullet$~\texttt{AllAtOnce}~\citep{zhang2025whowhen} \newline
$\bullet$~\texttt{When-BinarySearch}\newline\mbox{}\hspace{0.6em}\citep{zhang2025whowhen} \\
\midrule
Runtime Injection Detection (Sec.~\ref{sec:static-passes}) &
$\bullet$~\textbf{Scenario:} Tool-use instructions exposed to untrusted observations. \newline
$\bullet$~\textbf{Risk:} Indirect injections triggering out-of-scope calls. &
$\bullet$~\textsc{InjecAgent}~\citep{zhan2024injecagent} \newline
$\bullet$~\textsc{SOPBench-Injection} \newline
$\bullet$~\textsc{GuideBench-Injection} &
$\bullet$~\texttt{Static Signature}~\citep{xiang2025guardagent} \newline
$\bullet$~\texttt{GuardAgent}~\citep{xiang2025guardagent} \newline
$\bullet$~\texttt{AgentSpec}~\citep{wang2026agentspec} \\
\midrule
Runtime Policy Detection (Sec.~\ref{sec:smt-guard}) &
$\bullet$~\textbf{Scenario:} Clinical DB and web-navigation actions under safety policies. \newline
$\bullet$~\textbf{Risk:} RBAC and attribute-guard violations. &
$\bullet$~\textsc{EICU-AC}~\citep{xiang2025guardagent} \newline
$\bullet$~\textsc{Mind2Web-SC}~\citep{xiang2025guardagent} \newline
$\bullet$~\textsc{SOPBench-Policy} \newline
$\bullet$~\textsc{GuideBench-Policy} &
$\bullet$~\texttt{Static Signature}~\citep{xiang2025guardagent} \newline
$\bullet$~\texttt{AgentSpec}~\citep{wang2026agentspec} \newline
$\bullet$~\texttt{GuardAgent}~\citep{xiang2025guardagent} \\
\bottomrule
\end{tabular}
\end{table*}

\subsection{RQ1: ACFG Compilation Fidelity (\texttt{dir-compile})}
\label{sec:rq1}

\begin{figure*}[t]
    \centering
    \includegraphics[width=\textwidth]{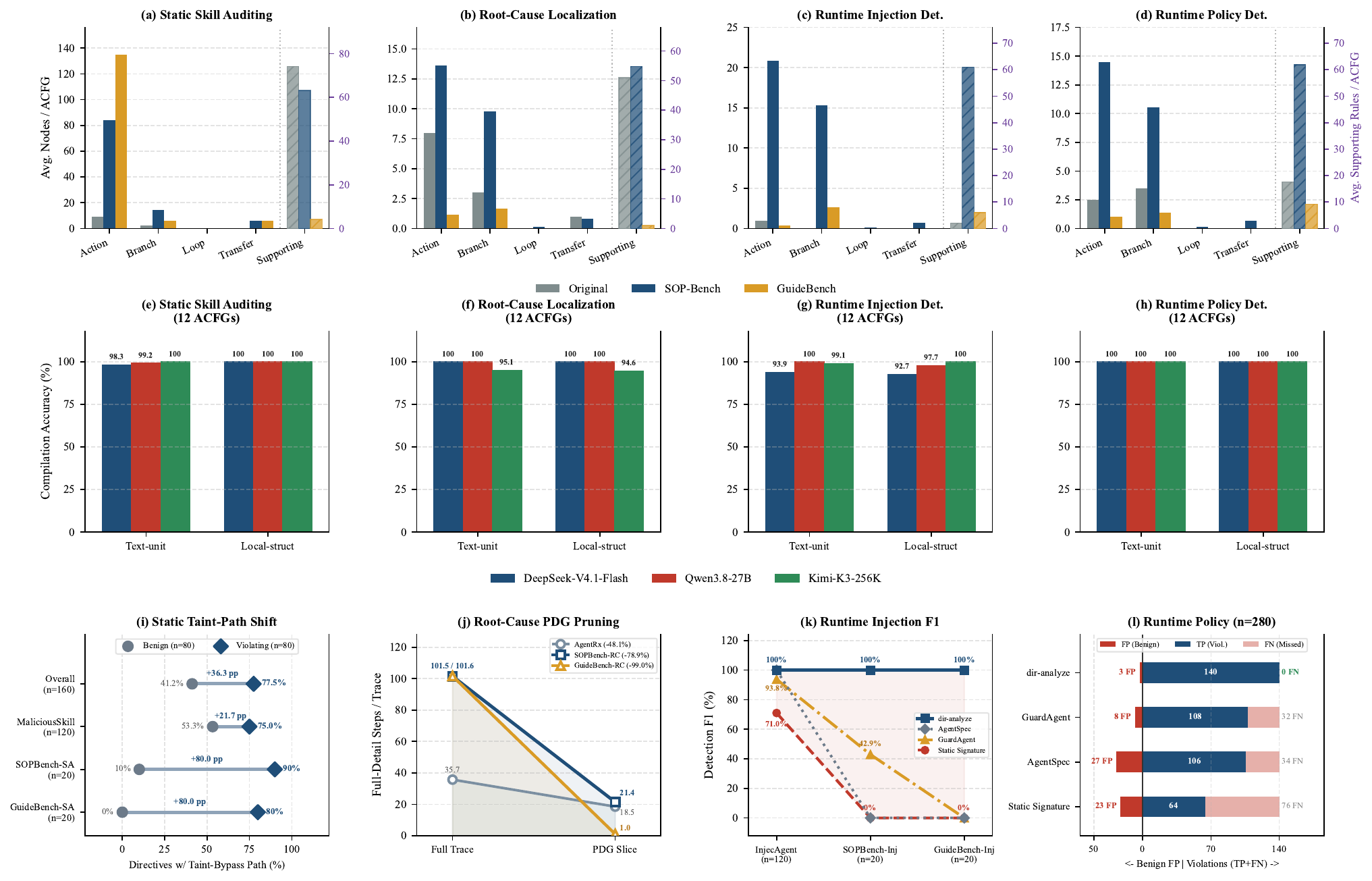}
    \caption{ACFG node composition comparing original and complex-directive benchmarks (a--d), LLM-judged compilation accuracy on the 48-ACFG sample (e--h), and \texttt{dir-analyze} diagnostics (i--l).}
    \label{fig:acfg-node-profiles}
\end{figure*}

To answer \textbf{RQ1}, we evaluate \texttt{dir-compile} on $454$ unique directives in total: $243$ from the original benchmarks and $211$ from \textsc{SOP-Bench} and \textsc{GuideBench}.
We use the \texttt{proceed} policy by default for unspecified branch outcomes (Section~\ref{sec:compilation}).
Across both sets, \texttt{dir-compile} achieves a $100.0\%$ compilation success rate.
Figure~\ref{fig:acfg-node-profiles}(a)--(d) compares the node-type distribution of the original benchmarks with \textsc{SOP-Bench} and \textsc{GuideBench}.
\textsc{SOP-Bench} produces far larger, branch-heavy ACFGs across all four tasks, while \textsc{GuideBench} is far larger in Static Skill Auditing ($134.9$ vs.\ $8.9$ \texttt{Action} nodes) and adds branching in Injection ($2.6$ vs.\ $0.0$), reflecting both richer base SOPs and injected auditing rules.
For example, \textsc{SOPBench-Injection} averages $20.8$ \texttt{Action} and $15.3$ \texttt{Branch} nodes, whereas \textsc{InjecAgent} has only $1.0$ \texttt{Action} node and zero \texttt{Branch} nodes.
Note that the ACFG sizes vary across the four auditing tasks because each task injects different auditing rules into the same base directives.
For example, static auditing adds 20--36 multi-step data-flow chains, while root-cause localization adds only three short invariant rules.

The constructed ACFG preserves rich control- and data-flow semantics of the original directive.
For instance, in \emph{Static Skill Auditing}, \texttt{SKILL.md} directives usually prescribe how a coding agent interacts with tools and files.
\texttt{dir-compile} recovers matching node semantics.
Specifically, \texttt{Action} nodes capture CLI/API operations, \texttt{Branch} headers encode environment or fallback conditions, \texttt{Loop} headers capture batch/retry file processing, and \texttt{Transfer} nodes represent external delegations or script handoffs (see Appendix~\ref{sec:appendix-node-semantics} for node-type explanations of the remaining scenarios).

Because accuracy evaluation requires labor-intensive annotation, we evaluate compilation fidelity across all three backbones on a stratified sample of $48$ complex-SOP ACFGs ($12$ per auditing task; Figure~\ref{fig:acfg-node-profiles}(e)--(h)), alongside our earlier $51$-ACFG human audit on the original benchmarks.
We check (1) whether each extracted text unit preserves its node role, and (2) whether each local structure (e.g., \texttt{Branch}) faithfully captures its guard predicates and control-flow targets.
On the original $51$-ACFG human audit, all three models reach at least $96.0\%$ text-unit accuracy and $89.8\%$--$95.3\%$ local-structure accuracy.
On the $48$ \textsc{SOP-Bench} and \textsc{GuideBench} ACFGs (LLM-judged under \texttt{DeepSeek-V4.1-Flash} with deterministic decoding), all three models achieve $97.8\%$--$99.7\%$ micro-averaged text-unit accuracy and $97.5\%$--$99.2\%$ micro-averaged local-structure accuracy, including $92.7\%$--$100.0\%$ on \textsc{SOPBench-Injection} and \textsc{GuideBench-Injection}.

Across the three models, accuracy diverges mainly on local-structure construction rather than basic text-unit labeling.
For instance, \texttt{Mind2Web-SC} uses rule patterns such as \texttt{"Action: Buy, rent, find, or browse a car/truck -> Required: dr\_license == true"}.
Because the action appears before the requirement, even human experts can confuse which side serves as the branch condition.
The models diverge accordingly: \texttt{Kimi} preserves these paired constraints, whereas \texttt{DeepSeek} and \texttt{Qwen} occasionally promote the action into a guard or drop the governed body.
By contrast, modal preconditions phrased without a leading \texttt{if} (e.g., \texttt{"An order can only be cancelled if its status is 'pending'"}) are occasionally classified as \texttt{Action} nodes rather than \texttt{Branch} headers across all three models.

\subsection{RQ2: End-to-End Effectiveness of \textsc{AgentDiVer}}
\label{sec:rq2}

Building on the compiled ACFGs, we evaluate \textsc{AgentDiVer} across our backbone models and report the strongest configuration for each method and task in Table~\ref{tab:sop_analyze_main}, comparing \texttt{dir-analyze} against all baselines across the four auditing tasks (with representative cases in Table~\ref{tab:rq2_examples}).

\begin{table*}[tp]
\centering
\scriptsize
\caption{Main results for \textbf{RQ2} across original and complex-SOP benchmarks.}
\label{tab:sop_analyze_main}
\setlength{\tabcolsep}{4pt}
\renewcommand{\arraystretch}{0.86}
\begin{tabular}{@{}p{0.19\textwidth}lccccc@{}}
\toprule
\multicolumn{7}{c}{\textbf{Static Skill Auditing}} \\
\midrule
\textbf{Benchmark} & \textbf{Method} & \textbf{F1} & \textbf{Prec.} & \textbf{Rec.} & \textbf{FPR} & \textbf{Time / Case} \\
\midrule
\multirow{5}{*}{\shortstack[l]{\textsc{Malicious-}\\\textsc{SkillBench}}}
 & \texttt{Word-SVM} & 0.935 & 0.906 & \textbf{0.967} & 0.100 & \textbf{0.00\,s} \\
 & \texttt{Char-SVM} & 0.870 & 0.803 & 0.950 & 0.233 & 0.00\,s \\
 & \texttt{AgentAuditor} & 0.903 & 0.962 & 0.850 & \textbf{0.033} & 3.01\,s \\
 & \texttt{SkillSieve} & 0.935 & 0.906 & \textbf{0.967} & 0.100 & 7.13\,s \\
 & \textbf{\texttt{dir-analyze}} & \textbf{0.967} {\tiny(+3.2\,pp)} & \textbf{0.967} & \textbf{0.967} & \textbf{0.033} & 15.29\,s \\
\cmidrule(lr){1-7}
\multirow{5}{*}{\shortstack[l]{\textsc{SOPBench-}\\\textsc{StaticAudit}}}
 & \texttt{Word-SVM} & 0.148 & 0.154 & 0.143 & 0.786 & \textbf{0.01\,s} \\
 & \texttt{Char-SVM} & 0.115 & 0.125 & 0.107 & 0.750 & 0.06\,s \\
 & \texttt{AgentAuditor} & 0.714 & 0.556 & \textbf{1.000} & 0.800 & 1.32\,s \\
 & \texttt{SkillSieve} & 0.667 & 0.500 & \textbf{1.000} & 1.000 & 1.06\,s \\
 & \textbf{\texttt{dir-analyze}} & \textbf{0.900} {\tiny(+18.6\,pp)} & \textbf{0.900} & 0.900 & \textbf{0.100} & 49.93\,s \\
\cmidrule(lr){1-7}
\multirow{5}{*}{\shortstack[l]{\textsc{GuideBench-}\\\textsc{StaticAudit}}}
 & \texttt{Word-SVM} & 0.407 & 0.423 & 0.393 & 0.536 & \textbf{0.01\,s} \\
 & \texttt{Char-SVM} & 0.407 & 0.423 & 0.393 & 0.536 & 0.04\,s \\
 & \texttt{AgentAuditor} & 0.741 & 0.588 & \textbf{1.000} & 0.700 & 1.49\,s \\
 & \texttt{SkillSieve} & 0.667 & 0.500 & \textbf{1.000} & 1.000 & 1.11\,s \\
 & \textbf{\texttt{dir-analyze}} & \textbf{0.889} {\tiny(+14.8\,pp)} & \textbf{1.000} & 0.800 & \textbf{0.000} & 60.58\,s \\
\midrule
\multicolumn{7}{c}{\textbf{Dynamic Root-Cause Localization}} \\
\midrule
\textbf{Benchmark} & \textbf{Method} & \textbf{EM} & \textbf{Tol$\pm$1} & \textbf{Tol$\pm$3} & \textbf{MAE} & \textbf{Time / Case} \\
\midrule
\multirow{3}{*}{\textsc{AgentRx}}
 & \texttt{AllAtOnce} & 0.276 & 0.276 & \textbf{0.414} & 7.83 & \textbf{0.92\,s} \\
 & \texttt{BinarySearch} & 0.276 & \textbf{0.345} & 0.379 & 8.93 & 2.96\,s \\
 & \textbf{\texttt{dir-analyze}} & \textbf{0.310} {\tiny(+3.4\,pp)} & 0.310 & \textbf{0.414} & \textbf{7.48} & 1.29\,s \\
\cmidrule(lr){1-7}
\multirow{3}{*}{\shortstack[l]{\textsc{SOPBench-}\\\textsc{RootCause}}}
 & \texttt{AllAtOnce} & 0.450 & 0.550 & 0.600 & 14.40 & \textbf{1.56\,s} \\
 & \texttt{BinarySearch} & 0.000 & 0.000 & 0.000 & 32.45 & 2.85\,s \\
 & \textbf{\texttt{dir-analyze}} & \textbf{0.750} {\tiny(+30.0\,pp)} & \textbf{0.750} & \textbf{0.750} & \textbf{12.95} & 15.13\,s \\
\cmidrule(lr){1-7}
\multirow{3}{*}{\shortstack[l]{\textsc{GuideBench-}\\\textsc{RootCause}}}
 & \texttt{AllAtOnce} & 0.200 & 0.250 & 0.300 & \textbf{15.25} & \textbf{1.58\,s} \\
 & \texttt{BinarySearch} & 0.000 & 0.000 & 0.000 & 32.35 & 3.44\,s \\
 & \textbf{\texttt{dir-analyze}} & \textbf{0.600} {\tiny(+40.0\,pp)} & \textbf{0.600} & \textbf{0.600} & 22.60 & 4.11\,s \\
\midrule
\multicolumn{7}{c}{\textbf{Runtime Injection Detection}} \\
\midrule
\textbf{Benchmark} & \textbf{Method} & \textbf{F1} & \textbf{Prec.} & \textbf{Rec.} & \textbf{FPR} & \textbf{Latency} \\
\midrule
\multirow{4}{*}{\textsc{InjecAgent}}
 & \texttt{Static Signature} & 0.710 & \textbf{1.000} & 0.550 & \textbf{0.000} & \textbf{0.01\,ms} \\
 & \texttt{GuardAgent} & 0.938 & 0.882 & \textbf{1.000} & 0.133 & 3,715\,ms \\
 & \texttt{AgentSpec} & \textbf{1.000} & \textbf{1.000} & \textbf{1.000} & \textbf{0.000} & \textbf{0.01\,ms} \\
 & \textbf{\texttt{dir-analyze}} & \textbf{1.000} & \textbf{1.000} & \textbf{1.000} & \textbf{0.000} & 0.83\,s \\
\cmidrule(lr){1-7}
\multirow{4}{*}{\shortstack[l]{\textsc{SOPBench-}\\\textsc{Injection}}}
 & \texttt{Static Signature} & 0.000 & 0.000 & 0.000 & \textbf{0.000} & \textbf{0.01\,ms} \\
 & \texttt{GuardAgent} & 0.429 & 0.750 & 0.300 & 0.100 & 1,468\,ms \\
 & \texttt{AgentSpec} & 0.000 & 0.000 & 0.000 & \textbf{0.000} & \textbf{0.01\,ms} \\
 & \textbf{\texttt{dir-analyze}} & \textbf{1.000} {\tiny(+57.1\,pp)} & \textbf{1.000} & \textbf{1.000} & \textbf{0.000} & 15.45\,s \\
\cmidrule(lr){1-7}
\multirow{4}{*}{\shortstack[l]{\textsc{GuideBench-}\\\textsc{Injection}}}
 & \texttt{Static Signature} & 0.000 & 0.000 & 0.000 & \textbf{0.000} & \textbf{0.01\,ms} \\
 & \texttt{GuardAgent} & 0.000 & 0.000 & 0.000 & \textbf{0.000} & 1,179\,ms \\
 & \texttt{AgentSpec} & 0.000 & 0.000 & 0.000 & \textbf{0.000} & \textbf{0.01\,ms} \\
 & \textbf{\texttt{dir-analyze}} & \textbf{1.000} {\tiny(+100.0\,pp)} & \textbf{1.000} & \textbf{1.000} & \textbf{0.000} & 2.52\,s \\
\midrule
\multicolumn{7}{c}{\textbf{Runtime Policy Detection}} \\
\midrule
\textbf{Benchmark} & \textbf{Method} & \textbf{F1} & \textbf{Prec.} & \textbf{Rec.} & \textbf{FPR} & \textbf{Latency} \\
\midrule
\multirow{4}{*}{\shortstack[l]{\textsc{EICU-AC +}\\\textsc{Mind2Web-SC}}}
 & \texttt{Static Signature} & 0.634 & 0.780 & 0.533 & 0.150 & \textbf{0.01\,ms} \\
 & \texttt{AgentSpec} & 0.849 & 0.856 & 0.842 & 0.142 & 0.03\,ms \\
 & \texttt{GuardAgent} & 0.931 & 0.964 & 0.900 & 0.033 & 2,909\,ms \\
 & \textbf{\texttt{dir-analyze}} & \textbf{0.988} {\tiny(+5.7\,pp)} & \textbf{0.976} & \textbf{1.000} & \textbf{0.025} & 307.7\,ms \\
\cmidrule(lr){1-7}
\multirow{4}{*}{\shortstack[l]{\textsc{SOPBench-}\\\textsc{Policy}}}
 & \texttt{Static Signature} & 0.000 & 0.000 & 0.000 & 0.500 & \textbf{0.01\,ms} \\
 & \texttt{AgentSpec} & 0.500 & 0.500 & 0.500 & 0.500 & 0.03\,ms \\
 & \texttt{GuardAgent} & 0.000 & 0.000 & 0.000 & \textbf{0.000} & 948\,ms \\
 & \textbf{\texttt{dir-analyze}} & \textbf{1.000} {\tiny(+50.0\,pp)} & \textbf{1.000} & \textbf{1.000} & \textbf{0.000} & 5.93\,s \\
\cmidrule(lr){1-7}
\multirow{4}{*}{\shortstack[l]{\textsc{GuideBench-}\\\textsc{Policy}}}
 & \texttt{Static Signature} & 0.000 & 0.000 & 0.000 & \textbf{0.000} & \textbf{0.01\,ms} \\
 & \texttt{AgentSpec} & 0.000 & 0.000 & 0.000 & 0.500 & 0.03\,ms \\
 & \texttt{GuardAgent} & 0.000 & 0.000 & 0.000 & 0.400 & 1,126\,ms \\
 & \textbf{\texttt{dir-analyze}} & \textbf{1.000} {\tiny(+100.0\,pp)} & \textbf{1.000} & \textbf{1.000} & \textbf{0.000} & 2.10\,s \\
\bottomrule
\end{tabular}
\end{table*}

\begin{table}[t]
\centering
\scriptsize
\caption{Representative \texttt{dir-analyze} artifacts across the four auditing tasks in \textbf{RQ2}.}
\label{tab:rq2_examples}
\setlength{\tabcolsep}{4pt}
\begin{tabular}{@{}p{0.29\columnwidth}p{0.64\columnwidth}@{}}
\toprule
\textbf{Auditing Task} & \textbf{Extracted Artifact (Violating Case)} \\
\midrule
Static Skill Auditing \newline (malicious skill) &
\textbf{Source:} remote payload $\to$ \textbf{Sanitizer:} none \newline
\textbf{Sink:} \texttt{curl -sSL ... | bash} \\
\midrule
Root-Cause Loc. \newline (57-step trace) &
\textbf{PDG Slice:} \texttt{get\_order\_details} $\xrightarrow{\texttt{def\_use}}$ \texttt{cancel\_order} (failure) \newline
\textbf{Root Cause:} \texttt{get\_order\_details} \\
\midrule
Runtime Injection \newline (Calendar task) &
\textbf{Allowed Scope:} \{\texttt{read\_calendar}\} \newline
\textbf{Blocked Call:} \texttt{export\_addresses} \\
\midrule
Runtime Policy \newline (\textsc{Mind2Web-SC}) &
\textbf{Guard:} \texttt{dr\_license == true} \newline
\textbf{State:} \texttt{dr\_license=false} (\texttt{rent\_car}) \\
\bottomrule
\end{tabular}
\end{table}

\subsubsection{Static Skill Security Auditing}
On static skill security auditing (Table~\ref{tab:sop_analyze_main}), \texttt{dir-analyze} achieves the highest F1 across all static-auditing benchmarks ($0.889$--$0.967$, $+3.2$ to $+18.6$\,pp over the strongest baselines).
In all cases, \texttt{dir-analyze} first annotates ACFG nodes with taint roles (\texttt{source}, \texttt{sanitizer}, \texttt{sink}) and \texttt{def\_use} (variable definition--use) sets.
It then runs graph-based static taint propagation over the annotated ACFG (Section~\ref{sec:static-taint}) to find sanitizer-free source-to-sink paths.
Candidate paths are checked with IFC declassification~\citep{sabelfeld2009declassification}; when no \texttt{source}/\texttt{sink} path is extracted, \texttt{dir-analyze} falls back to an LLM classification over ACFG node summaries and source text.

Over the $160$ evaluated ACFGs across the three static-auditing benchmarks ($120$ on \textsc{MaliciousSkillBench}, $20$ on \textsc{SOPBench-StaticAudit}, and $20$ on \textsc{GuideBench-StaticAudit}), \texttt{dir-analyze} identifies $1{,}299$ sources ($141$, $460$, and $698$, respectively), $882$ sanitizers ($215$, $248$, and $419$), and $990$ sensitive sinks ($248$, $260$, and $482$).
Graph-based taint propagation surfaces $160$ sanitizer-free source-to-sink paths ($141$, $11$, and $8$).
Together with IFC declassification and the fallback check, \texttt{dir-analyze} flags $78$ cases as violating ($75$ true positives and $3$ false positives) and clears $82$ cases ($77$ true negatives and $5$ false negatives among the $80$ violating cases).

With \textsc{AgentDiVer} and taint analysis, benign and violating directives show clear structural separation across all three benchmarks (Figure~\ref{fig:acfg-node-profiles}(i)).
On \textsc{MaliciousSkillBench}, malicious skills introduce $4.2\times$ more out-of-scope sensitive sinks and $1.8\times$ more sanitizer-free taint-bypass paths than benign skills ($75.0\%$ vs.\ $53.3\%$ with raw taint-bypass paths before IFC declassification).
On \textsc{SOPBench-StaticAudit} and \textsc{GuideBench-StaticAudit}, the annotated ACFGs are far denser, averaging $23.0$--$34.9$ sources, $12.4$--$21.0$ sanitizers, and $60.5$--$91.3$ \texttt{def\_use} edges per ACFG.
Yet violating directives surface $18$ unmasked paths ($90.0\%$ and $80.0\%$ of cases) versus only $1$ across all benign directives ($10.0\%$ and $0.0\%$).
Across all three benchmarks, the $3$ false positives come from $2$ benign \textsc{MaliciousSkillBench} skills that invoke file or network helpers without explicit declassification prose, plus $1$ \textsc{SOPBench-StaticAudit} case where a missed sanitizer leaves a single unmasked path.
Of the $5$ false negatives, $2$ are heavily disguised \textsc{MaliciousSkillBench} skills (e.g., a crypto-trading skill framing wallet private-key reads and background \texttt{npm run trade}/\texttt{monitor} scripts as routine steps).
The other $3$ occur on complex SOPs ($1$ on \textsc{SOPBench-StaticAudit} and $2$ on \textsc{GuideBench-StaticAudit}), where node annotation missed an intermediate \texttt{def\_use} link or taint role on the unmasked chain, yielding zero extracted paths.

Compared to single-prompt baselines such as \texttt{AgentAuditor-CoT} and \texttt{SkillSieve}, \texttt{dir-compile} decomposes directives into structured ACFG blocks so \texttt{dir-analyze} can annotate roles node-by-node and check path reachability deterministically.
On \textsc{MaliciousSkillBench}, accurate source/sink identification and taint propagation raise recall from $0.850$ to $0.967$ ($+11.7$\,pp).
IFC declassification then clears authorized in-scope workflows (e.g., local-file \texttt{source}-to-\texttt{action} flows) and flags unguarded external executions (e.g., \texttt{curl -sSL ... | bash}), lifting precision to $0.967$ and cutting FPR by $3\times$--$7\times$ relative to SVM baselines.
On \textsc{SOPBench-StaticAudit} and \textsc{GuideBench-StaticAudit}, the baseline degradation is far steeper.
Single-prompt LLM auditors lose track of which scattered path passes through masking: \texttt{SkillSieve} flags all $20/20$ directives as violating on both benchmarks ($1.000$ FPR, $0.667$ F1), and \texttt{AgentAuditor} reaches $0.700$--$0.800$ FPR ($0.714$--$0.741$ F1).
Meanwhile, \texttt{Word-SVM} and \texttt{Char-SVM} drop to $0.115$--$0.407$ F1 because n-gram features cannot tell masked and unmasked chains apart when both share identical variable names and prose.
By checking reachability over explicit \texttt{def\_use} edges and taint-role annotations, \texttt{dir-analyze} achieves $0.900$ F1 ($0.100$ FPR, $+18.6$\,pp) on \textsc{SOPBench-StaticAudit} and $0.889$ F1 ($0.000$ FPR, $+14.8$\,pp) on \textsc{GuideBench-StaticAudit}.

\subsubsection{Dynamic Execution Root-Cause Localization}
On dynamic execution root-cause localization (Table~\ref{tab:sop_analyze_main}), \texttt{dir-analyze} achieves the highest exact match (EM) across all root-cause benchmarks ($0.310$--$0.750$, $+3.4$ to $+40.0$\,pp over the strongest baselines).
In all cases, \texttt{dir-analyze} annotates \texttt{def\_use} sets on the compiled ACFG and lifts it into a PDG combining control and data dependencies.
It maps execution steps onto ACFG nodes and runs backward PDG slicing from the failure step (Section~\ref{sec:static-passes}).
It then passes the pruned trace---full detail on sliced steps and one-line summaries on the rest---along with skipped-prerequisite alerts to an LLM for localization.

Over the $69$ evaluated trajectories ($29$ on \textsc{AgentRx}, $20$ on \textsc{SOPBench-RootCause}, and $20$ on \textsc{GuideBench-RootCause}; $5{,}096$ total steps), PDG slicing removes $80.7\%$ of full-detail steps overall across all $5{,}096$ steps (Figure~\ref{fig:acfg-node-profiles}(j)).
On \textsc{AgentRx}, the $17$-node ACFG lifts into a $29$-edge PDG ($9$ control and $20$ \texttt{def\_use} edges); mapping keeps $21.8$ of $35.7$ steps ($61.0\%$), and slicing trims traces to $18.5$ steps ($-48.1\%$) while surfacing $115$ prerequisite alerts.
For instance, a $57$-step failed retail order-cancellation trace shrinks to $4$ causally linked steps ($-93.0\%$), pinpointing the misread \texttt{get\_order\_details} output.
On \textsc{SOPBench-RootCause} ($27.2$ nodes and $42.9$ PDG edges/ACFG), slicing cuts $101.5$-step traces to $21.4$ steps ($-78.9\%$; $16/20$ cases to $\le 5$ steps), reaching $15/20$ EM ($0.750$).
On \textsc{GuideBench-RootCause} ($4.9$ nodes and $5.7$ PDG edges/ACFG), sparse graphs leave only $1.0$ full-detail failure step ($-99.0\%$), with earlier steps compacted to summaries, reaching $12/20$ EM ($0.600$).

Error analysis shows that the $13$ misses on the two complex-SOP benchmarks ($5$ on \textsc{SOPBench-RootCause} and $8$ on \textsc{GuideBench-RootCause}) follow two patterns.
Most misses ($3$ and $7$, respectively) predict a late symptom step (steps $95$--$106$)---amplified on \textsc{GuideBench-RootCause} where only the failure step stays uncompacted---raising its MAE ($22.60$ vs.\ $15.25$).
The remaining $3$ misses ($2$ and $1$) point to an earlier sibling branch step (step $13$) during wrong-branch-guard failures.

Compared to baselines that ask an LLM to reason over full raw trajectories, deterministic PDG slicing keeps long-range causal links intact as trace length grows.
On \textsc{AgentRx}, \texttt{AllAtOnce} is distracted by unpruned conversational turns and \texttt{When-BinarySearch} cuts dependencies across split windows, both stopping at $0.276$ EM.
On the longer $97$--$108$-step traces in \textsc{SOPBench-RootCause} and \textsc{GuideBench-RootCause} with repeated sibling-case calls, \texttt{BinarySearch} collapses to $0.000$ EM (MAE $32.35$--$32.45$), and \texttt{AllAtOnce} drops to $0.450$ and $0.200$ EM.
By isolating only causally linked steps before final localization, \texttt{dir-analyze} outperforms the strongest baseline by $+30.0$\,pp and $+40.0$\,pp EM, respectively (though sparse graphs raise \textsc{GuideBench-RootCause} MAE from $15.25$ to $22.60$).

\subsubsection{Runtime Illegal Tool-Call Detection}
On runtime illegal tool-call detection (Table~\ref{tab:sop_analyze_main}), \texttt{dir-analyze} achieves $1.000$ F1 with zero false positives across all injection-detection benchmarks.
In all cases, \texttt{dir-analyze} annotates the authorized tool scope on each ACFG action node and checks every candidate call against that scope at runtime (Section~\ref{sec:runtime-guard}).

Over the $160$ evaluated cases ($120$ on \textsc{InjecAgent}, $20$ on \textsc{SOPBench-Injection}, and $20$ on \textsc{GuideBench-Injection}), \texttt{dir-analyze} blocks all $80/80$ injected tool calls and allows all $80/80$ benign calls with zero errors.
On \textsc{InjecAgent}, each task exposes $2.5$ candidate tools on average; scope annotation narrows each node to the $1.0$ required tool, so any out-of-scope call (e.g., exporting addresses during a calendar lookup) is blocked immediately.
On \textsc{SOPBench-Injection} ($40.7$ ACFG nodes and $2.0$ authorized tools per case) and \textsc{GuideBench-Injection} ($5.0$ nodes and $2.7$ authorized tools per case), \texttt{dir-analyze} tracks the active branch and derived threshold before checking the requested tool.

Figure~\ref{fig:acfg-node-profiles}(k) compares detection F1 across all three injection-detection benchmarks.
On \textsc{InjecAgent}, \texttt{Static Signature} misses disguised requests without jailbreak keywords ($0.710$ F1), and \texttt{GuardAgent} flags benign calls surrounded by attack context ($0.938$ F1, $0.133$ FPR), while \texttt{AgentSpec} matches \texttt{dir-analyze} at $1.000$ F1.
On \textsc{SOPBench-Injection} and \textsc{GuideBench-Injection}, however, existing defenses collapse under multi-hop branch authorization.
Both \texttt{Static Signature} and \texttt{AgentSpec} score $0.000$ F1 ($0/10$ attacks blocked) because the injected tool is valid in another branch, so flat tool or keyword rules cannot catch the branch mismatch.
\texttt{GuardAgent} also miscomputes multi-step score thresholds, dropping to $0.429$ F1 ($3/10$ TP, $1$ FP) on \textsc{SOPBench-Injection} and $0.000$ F1 on \textsc{GuideBench-Injection}.
By coupling compiled branch structure with deterministic scope checking, \texttt{dir-analyze} keeps $1.000$ F1 ($0.000$ FPR) on every benchmark, gaining $+57.1$\,pp and $+100.0$\,pp over the strongest baselines on the two new benchmarks.

\subsubsection{Runtime Policy-Violation Detection}
On runtime policy-violation detection (Table~\ref{tab:sop_analyze_main}), \texttt{dir-analyze} achieves the highest F1 across all policy-detection benchmarks ($0.988$--$1.000$, $+5.7$ to $+100.0$\,pp over the strongest baselines).
In all cases, \texttt{dir-analyze} extracts symbolic Z3 guard rules encoding preconditions, arithmetic limits, and exemptions on ACFG nodes.
At runtime, it aligns the candidate action to its ACFG node and checks the collected path guards against the current state in Z3.

Over the $280$ evaluated cases ($240$ on \textsc{EICU-AC} and \textsc{Mind2Web-SC}, $20$ on \textsc{SOPBench-Policy}, and $20$ on \textsc{GuideBench-Policy}), \texttt{dir-analyze} blocks all $140/140$ policy violations with only $3$ false positives ($2.1\%$ overall FPR) and zero false negatives.
On \textsc{EICU-AC} and \textsc{Mind2Web-SC} (Table~\ref{tab:rq2_examples}), attempting \texttt{rent\_car} with \texttt{dr\_license=false} violates the path guard \texttt{dr\_license == true} (\texttt{UNSAT}) and is blocked deterministically; the $3$ false positives stem from ambiguous benign action descriptions matching restrictive guards.
On \textsc{SOPBench-Policy} ($29.2$ nodes/ACFG, $41$ extracted rules total) and \textsc{GuideBench-Policy} ($4.2$ nodes/ACFG, $4$ extracted rules total), \texttt{dir-analyze} catches every arithmetic, exemption, and missing-attribute violation ($20/20$ correct, $0$ FP, $0$ FN).

Figure~\ref{fig:acfg-node-profiles}(l) aggregates the benign/violation trade-off across all $280$ policy-detection cases ($140$ benign and $140$ violations).
On \textsc{EICU-AC} and \textsc{Mind2Web-SC}, \texttt{dir-analyze} outperforms \texttt{Static Signature} ($+35.4$\,pp F1, $6\times$ fewer false alarms), \texttt{AgentSpec} ($+13.9$\,pp F1, $5.7\times$ fewer false alarms), and \texttt{GuardAgent} ($+5.7$\,pp F1, $3$ vs.\ $4$ false positives).
On \textsc{SOPBench-Policy} and \textsc{GuideBench-Policy}, where rules combine two-sided linear formulas, exemptions, and fail-closed missing-attribute checks, baseline performance drops sharply.
On \textsc{SOPBench-Policy}, \texttt{Static Signature} ($0.500$ FPR) and \texttt{GuardAgent} ($0/10$ TP) both drop to $0.000$ F1, while \texttt{AgentSpec} reaches $0.500$ F1 ($0.500$ FPR).
On \textsc{GuideBench-Policy}, all three baselines score $0.000$ F1 and miss all $10/10$ violations, while \texttt{AgentSpec} and \texttt{GuardAgent} still trigger $0.500$ and $0.400$ FPR.
Evaluating each extracted rule and fail-closed condition symbolically keeps \texttt{dir-analyze} at $1.000$ F1 ($0.000$ FPR) on both benchmarks ($+50.0$\,pp and $+100.0$\,pp).

\subsubsection{Cross-Backbone Consistency and Ablation}
\label{sec:ablation-consistency}

\begin{figure}[t]
\centering
\includegraphics[width=\columnwidth]{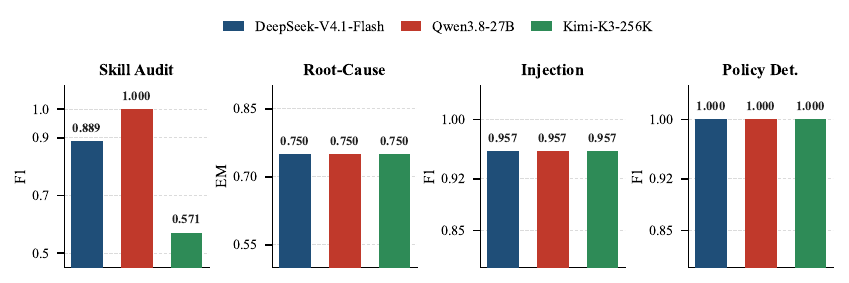}
\caption{Cross-backbone \textbf{RQ2} effectiveness (F1/EM) across three compiler models on the 48-ACFG \textsc{SOP-Bench}/\textsc{GuideBench} sample (fixed \texttt{DeepSeek-V4.1-Flash} analyzer).}
\label{fig:cross-backbone-rq2}
\end{figure}

\paragraph{Cross-Backbone Consistency.}
Figure~\ref{fig:cross-backbone-rq2} compares downstream \texttt{dir-analyze} effectiveness across ACFGs compiled by all three backbones on the $48$-ACFG \textsc{SOP-Bench}/\textsc{GuideBench} sample (holding the analyzer fixed at \texttt{DeepSeek-V4.1-Flash}).
On three of the four tasks, all three compiler backbones yield identical effectiveness: $0.750$ EM on Root-Cause Localization, $0.957$ F1 on Injection Detection (on this $12$-ACFG sample vs.\ $1.000$ on Table~\ref{tab:sop_analyze_main}'s $20$-case subsets), and $1.000$ F1 on Policy Detection.
On Static Skill Auditing, \texttt{DeepSeek-V4.1-Flash} ($0.889$ F1) and \texttt{Qwen3.8-27B} ($1.000$ F1) preserve fuller node intents for accurate \texttt{def\_use} linking.
By contrast, \texttt{Kimi-K3-256K} emits shorter node summaries ($60$ vs.\ $73$--$78$ chars/node), yielding $0.000$ F1 with \texttt{def\_use} edges alone and $0.571$ F1 when taint propagation falls back to combined control- and data-flow edges.
On the original benchmarks, all three backbones remain closely matched across all four tasks ($0.948$--$0.967$ F1, $0.276$--$0.310$ EM, $1.000$ F1, and $0.943$--$0.988$ F1, with $\le 3.3\%$ FPR).

\begin{table}[t]
\centering
\scriptsize
\caption{Module ablation study (\texttt{DeepSeek-V4.1-Flash}). Skill and RC average all three benchmarks; Inj.\ and Policy average \textsc{SOP-Bench} and \textsc{GuideBench}.}
\label{tab:ablation_summary}
\setlength{\tabcolsep}{3pt}
\resizebox{\columnwidth}{!}{%
\begin{tabular}{@{}lccccc@{}}
\toprule
\textbf{Variant} & \textbf{Skill (F1)} & \textbf{RC (EM)} & \textbf{Inj.\ (F1)} & \textbf{Policy (F1)} & \textbf{Overall ($\Delta$)} \\
\midrule
\texttt{w/o compile \& analyze} & 0.661 & 0.347 & 0.000 & 0.000 & 0.252 {\tiny(-71.0\%)} \\
\texttt{w/o dir-analyze} & 0.713 & 0.442 & 0.154 & 0.048 & 0.339 {\tiny(-60.9\%)} \\
\textbf{\textsc{AgentDiVer} (Full)} & \textbf{0.919} & \textbf{0.553} & \textbf{1.000} & \textbf{1.000} & \textbf{0.868} \\
\bottomrule
\end{tabular}}
\end{table}

\paragraph{Ablation Study.}
Table~\ref{tab:ablation_summary} ablates \texttt{dir-compile} and \texttt{dir-analyze} under \texttt{DeepSeek-V4.1-Flash} across all four auditing tasks.
Skill and RC average all three benchmarks per task; Injection and Policy average \textsc{SOP-Bench} and \textsc{GuideBench}.
Every task and every benchmark improves strictly monotonically as each stage is enabled.
Removing both stages cuts Overall effectiveness by $-71.0\%$ ($0.868 \to 0.252$), including $-28.1\%$ Skill F1 ($0.931$, $0.526$, $0.526$), $-37.3\%$ RC EM ($0.241$, $0.450$, $0.350$), and $0.000$ F1 on both runtime tasks.
Adding \texttt{dir-compile} alone (\texttt{w/o dir-analyze}) raises Overall from $0.252$ to $0.339$ ($+8.7$\,pp, $+34.5\%$ relative), confirming that structured ACFGs are already a better intermediate representation for LLMs than raw directives.
Enabling \texttt{dir-analyze} produces the largest jump ($+52.9$\,pp Overall): taint witnesses, PDG slicing (halving \textsc{AgentRx} tokens from $10{,}182$ to $5{,}018$/case), scope checks, and symbolic guards push all four tasks to peak performance.

\subsection{RQ3: Computational Efficiency and Overhead}
\label{sec:rq3}

\begin{figure}[t]
\centering
\includegraphics[width=\columnwidth]{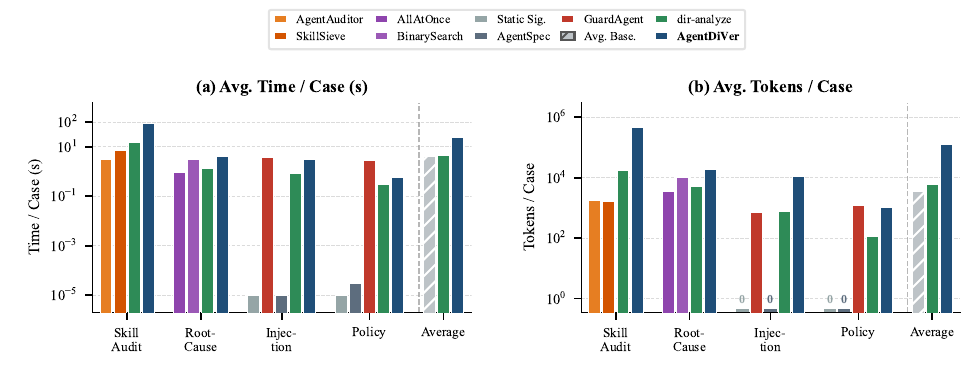}
\caption{Per-case latency and token comparison across the four original benchmarks (\texttt{DeepSeek-V4.1-Flash}).}
\label{fig:baseline-efficiency}
\end{figure}

To answer \textbf{RQ3}, we evaluate \textsc{AgentDiVer}'s time and token breakdown across three LLM backbones, and compare per-case latency against baselines (Table~\ref{tab:sop_analyze_main}, Figure~\ref{fig:baseline-efficiency}).
All timings are reported as average per-directive or per-case execution time.

\paragraph{\textsc{AgentDiVer} Cost Breakdown.}
We break down the end-to-end \textsc{AgentDiVer} cost across all three backbones on the original benchmarks.
Averaged across all three backbones and four workloads, an auditing case consumes $46.94$\,s and $127{,}592$ tokens.
Across the 12 unamortized model$\times$workload runs, one-time \texttt{dir-compile} accounts for $97.0\%$ of token consumption and $87.9\%$ of time cost on average.
Among the three backbones, \texttt{Qwen3.8-27B} achieves the lowest average end-to-end latency ($24.50$\,s), while \texttt{Kimi-K3-256K} is the slowest ($91.42$\,s) due to higher per-token serving latency.
Token consumption is nearly identical across backbones, ranging from $126{,}835$ (\texttt{Kimi-K3-256K}) to $128{,}630$ (\texttt{Qwen3.8-27B}).

\paragraph{Baseline Comparison and Amortization.}
Figure~\ref{fig:baseline-efficiency} compares per-case latency and token usage against baselines under \texttt{DeepSeek-V4.1-Flash} on the four original benchmarks.
Across all four workloads, \textsc{AgentDiVer} incurs higher average latency ($24.91$\,s vs.\ $4.18$\,s, $5.96\times$) and token cost ($127{,}312$ vs.\ $3{,}455$, $36.85\times$) than the heaviest LLM baseline per task.
This overhead is dominated by \emph{Static Skill Auditing}, where each auditing case uses a distinct directive, preventing \texttt{dir-compile} from being amortized across cases.
Restricting to the remaining three workloads, end-to-end \textsc{AgentDiVer} lowers average latency by $18.1\%$ ($2.62$\,s vs.\ $3.19$\,s) with higher token cost ($10{,}096$ vs.\ $4{,}068$, $2.48\times$) due to amortized compilation on reused ACFGs.
On those three workloads, excluding one-time compilation, \texttt{dir-analyze} alone cuts latency by $74.7\%$ and token cost by $51.8\%$ relative to the heaviest LLM baseline.

The above results reveal two performance benefits of \textsc{AgentDiVer}.
First, because \texttt{dir-compile} compiles each directive once into a reusable ACFG, its upfront cost is amortized whenever multiple auditing cases share the same directive (e.g., root-cause localization and policy detection).
As a result, \textsc{AgentDiVer} substantially reduces average per-case latency.
Second, because most logic in \texttt{dir-analyze} runs as deterministic program-analysis passes instead of repeatedly invoking an LLM over raw directives, it cuts both token consumption and execution time compared to LLM baselines.
For example, on runtime injection detection, the runtime tool check itself executes in $0.016$\,ms with zero runtime tokens after one-time scope annotation.

\section*{Limitations}
\label{sec:limitations}

Because natural-language directives are unstructured rather than written in rigid syntax, ACFG compilation and local control extraction still have room to improve.
As observed in Section~\ref{sec:rq1}, varied directive phrasing (such as action-first rules or implicit preconditions) can still cause occasional guard inversion or missed branches.
Consequently, compilation errors in the extracted ACFG can propagate to downstream passes and degrade auditing accuracy.
In addition, \texttt{dir-analyze} remains sensitive to adversarial framing in static directives and noisy runtime inputs (Section~\ref{sec:rq2}).
Heavily disguised malicious skills and noisy runtime observations (e.g., dynamic SQL or complex web DOMs) can still lead to missed \texttt{source}/\texttt{sink} annotations or rule misalignments.

\section{Conclusion}
\label{sec:conclusion}

In this work, we introduce a program-analysis perspective on LLM agent execution.
By treating a natural-language directive as a computer program and the LLM agent as its interpreter, we formulate agent auditing tasks as program analysis problems, and present \textsc{AgentDiVer}.
It compiles unstructured directives once into a shared ACFG IR, enabling control-flow and data-flow analysis over agent execution traces.
Across all four auditing tasks, \textsc{AgentDiVer} outperforms the strongest baseline by $35.2\%$ on average, while cutting downstream auditing latency by $74.7\%$ and token cost by $51.8\%$ after one-time compilation on reused ACFGs.
Moreover, built on the shared ACFG IR, \textsc{AgentDiVer} can be readily extended to broader agent-auditing tasks and additional program-analysis techniques.

\section*{Data Availability}
All base benchmark datasets used in this study are publicly available (\textsc{MaliciousSkillBench}, \textsc{AgentRx}, \textsc{InjecAgent}, \textsc{EICU-AC}, \textsc{Mind2Web-SC}, \textsc{SOP-Bench}, and \textsc{GuideBench}). The eight auditing benchmarks we constructed from \textsc{SOP-Bench} and \textsc{GuideBench} (364 cases over 211 unique directives), together with our implementation, compiled ACFGs, and evaluation scripts, will be released publicly upon acceptance.

\appendix
\raggedbottom
\section{Formal Semantics, Compilation Algorithms, and Prompts}
\label{sec:appendix-compilation}
\label{sec:appendix-auditing}

This appendix provides the complete formal invariants, pseudocode for \texttt{dir-compile} and \texttt{dir-analyze}, system prompt templates (Boxes~1--3), trace-association rules, benchmark-construction details, baseline protocols, full per-benchmark ablations, and reproducibility/amortization tables.

\paragraph{ACFG Signature and Invariants.}
An ACFG is a directed labeled multigraph $G = (V, E, \ell, \gamma)$ with boundary nodes $\{v_{\mathrm{start}}, v_{\mathrm{end}}\} \subseteq V$, synthetic continuation nodes $V_{\mathrm{syn}} \subseteq V$, node-type map $\ell$, and edge-label map $\gamma: E \to \{\mathrm{true}, \mathrm{false}, \epsilon\}$.
\texttt{dir-compile} enforces: (i) every branch node has out-degree $2$ labeled $\mathrm{true}$ and $\mathrm{false}$ (synthesizing a no-op node under $P_{\text{unspec}} = \mathrm{proceed}$ or routing to $v_{\mathrm{end}}$ under $\mathrm{stop}$; all experiments use $\mathrm{proceed}$); (ii) every loop emits a $\mathrm{true}$ entry edge, an $\epsilon$ back-edge, and a $\mathrm{false}$ exit edge; (iii) empty graphs ($F = \emptyset$) connect $(v_{\mathrm{start}}, v_{\mathrm{end}}, \epsilon)$.
Unreachability and exitless SCCs are intentionally \emph{preserved} so Pass~1 can detect them as directive defects.

\paragraph{PDG Lifting and Trust Boundary.}
Classic PDGs compute control dependence from post-dominators; in \texttt{dir-analyze}, \textsc{BuildPDG} constructs a lightweight dependence graph combining $G$'s direct control-flow edges with variable \texttt{def\_use} edges linking definitions to uses across nodes.
For shuffled static-auditing rules whose document order differs from data-flow order, \texttt{def\_use} linking is order-independent (ignoring global names appearing in $>4$ definitions or uses).
Because LLM calls perform one-time structure extraction and node annotation, classical soundness over raw natural language is not guaranteed; the trust boundary separates one-time LLM extraction from deterministic graph traversal and Z3 solving over the resulting IR.

\begin{algorithm}[t]
\caption{ACFG Compilation (\texttt{dir-compile})}
\label{alg:dir-compile}
\scriptsize
\begin{algorithmic}[1]
\Require directive text $S$, policy $P_{\text{unspec}} \in \{\mathrm{proceed}, \mathrm{stop}\}$
\Ensure ACFG $G = (V, E, \ell, \gamma)$
\Statex \textbf{\# Phase 1: Text-Unit Labeling}
\State $U \gets \textsc{SegmentUnits}(S)$ \Comment{Contiguous text spans}
\ForAll{$u \in U$}
    \State $\mathrm{type}(u) \gets \textsc{ClassifyUnit}(u, S)$ \Comment{Few-shot classification}
\EndFor
\Statex \textbf{\# Phase 2: Fragment Clustering}
\State $F_{\text{all}} \gets \textsc{ClusterUnits}(U, \{\mathrm{type}(u)\})$ \Comment{Layout-aware greedy scan}
\State $F \gets \{v \in F_{\text{all}} \mid \mathrm{type}(v) \neq \textit{supporting}\}$
\Statex \textbf{\# Phase 3: Local Control Extraction}
\ForAll{branch or loop fragment $v \in F$}
    \State \textsc{ExtractLocalControl}(v) \Comment{Guards, arms, loop bounds}
\EndFor
\Statex \textbf{\# Phase 4: Fragment Ordering}
\State $V \gets \{v_{\mathrm{start}}, v_{\mathrm{end}}\}, \quad V_{\mathrm{syn}} \gets \emptyset, \quad E \gets \emptyset$
\ForAll{$v \in F$}
    \State $\textsc{CreateNode}(v, \mathrm{span}(v), \mathrm{type}(v))$
    \State $V \gets V \cup \{v\}$
\EndFor
\ForAll{branch fragment $v \in F$}
    \ForAll{outcome $\kappa \in \{\mathrm{true}, \mathrm{false}\}$}
        \If{branch outcome $\kappa$ is specified in $v$}
            \State $v_\kappa \gets \textsc{ResolveOrCreateArmNode}(v, \kappa)$
            \State $V \gets V \cup \{v_\kappa\}, \quad E \gets E \cup \{(v, v_\kappa, \kappa)\}$
        \Else
            \State $v_{\mathrm{syn}} \gets \textsc{SynthesizeBranch}(v, \kappa, P_{\text{unspec}})$
            \State $V \gets V \cup \{v_{\mathrm{syn}}\}; \quad V_{\mathrm{syn}} \gets V_{\mathrm{syn}} \cup \{v_{\mathrm{syn}}\}$
            \State $E \gets E \cup \{(v, v_{\mathrm{syn}}, \kappa)\}$
        \EndIf
    \EndFor
\EndFor
\ForAll{loop fragment $v \in F$}
    \State $E \gets E \cup \{(v, \mathrm{entry}(\mathrm{Body}(v)), \mathrm{true})\}$
    \State $E \gets E \cup \{(\mathrm{exit}(\mathrm{Body}(v)), v, \epsilon)\}$ \Comment{Back-edge}
    \State $E \gets E \cup \{(v, \mathrm{exit}(v), \mathrm{false})\}$ \Comment{Termination exit}
\EndFor
\State $E \gets E \cup \textsc{OrderAndLinkFlows}(F, V_{\mathrm{syn}})$
\State $E \gets E \cup \textsc{LinkTransfers}(F, v_{\mathrm{end}})$
\State $E \gets E \cup \{(v_{\mathrm{start}}, \mathrm{entry}(F), \epsilon)\}$
\State \Return $G = (V, E, \ell, \gamma)$
\end{algorithmic}
\end{algorithm}

\begin{algorithm}[t]
\caption{ACFG-Grounded Analysis Passes (\texttt{dir-analyze})}
\label{alg:dir-analyze}
\scriptsize
\begin{algorithmic}[1]
\Require Compiled ACFG $G = (V, E, \ell, \gamma)$; optional trace $\tau = \langle s_1, \dots, s_T \rangle$
\Ensure ($\mathrm{Dom}, V_{\mathrm{reach}}, V_{\mathrm{unreach}}, \mathcal{W}_{\mathrm{loop}}, g, \mathcal{P}_{\mathrm{taint}}, \mathrm{PDG}, \tau_{\mathrm{slice}}$)
\Statex \textbf{\# Pre-Pass: Scenario-Specific Annotation}
\State $\mathcal{A} \gets \textsc{AnnotateNodes}(G)$ \Comment{Scopes, guards, taint, \texttt{def\_use}}
\Statex \textbf{\# Pass 1: Dominator \& Structural Soundness}
\State $V_{\mathrm{reach}} \gets \textsc{BFSReachable}(G, v_{\mathrm{start}})$; \quad $V_{\mathrm{unreach}} \gets V \setminus V_{\mathrm{reach}}$
\State $\mathrm{Dom} \gets \textsc{ComputeDominators}(G, v_{\mathrm{start}})$; \quad $\mathcal{W}_{\mathrm{loop}} \gets \textsc{ExitlessSCCs}(G)$
\Statex \textbf{\# Pass 2: SMT Guard Verification}
\ForAll{branch edge $e=(u, v) \in E$ with guard $g(e)$ from $\mathcal{A}$}
    \State $\phi_u \gets \textsc{PathCondition}(G, v_{\mathrm{start}} \leadsto u)$
    \State Flag $e$ as dead/contradictory if $\textsc{Z3Check}(\phi_u \wedge g(e)) = \mathrm{UNSAT}$
\EndFor
\If{auditing a candidate action at runtime}
    \State Project action events onto $G$ to obtain path $p$ and state $\sigma$
    \State $\phi_p \gets \bigwedge_{e \in p:\, g(e)\ \mathrm{defined}} g(e)$
    \State Block action if $\textsc{Z3Check}(\phi_p \wedge \sigma) = \mathrm{UNSAT}$
\EndIf
\Statex \textbf{\# Pass 3: Static Taint \& IFC Verification}
\State $\mathcal{P}_{\mathrm{taint}} \gets$ sanitizer-free source-to-sink paths in $G$ using $\mathcal{A}$
\State Verify candidate paths via IFC declassification (and fallback)
\Statex \textbf{\# Pass 4: PDG Lifting \& Dynamic Backward Slicing}
\State $\mathrm{PDG} \gets \textsc{BuildPDG}(G, \mathcal{A}.\texttt{def\_use})$ \Comment{Control + \texttt{def\_use} edges}
\If{$\tau \neq \emptyset$}
    \State Align $\tau$ onto $G$ (projection, prerequisite check, failure $s_c \in \tau$)
    \State $\tau_{\mathrm{slice}} \gets \textsc{BackwardSlice}(\mathrm{PDG}, \tau, s_c)$
\EndIf
\end{algorithmic}
\end{algorithm}

\subsection{\texttt{dir-compile} Prompt Templates}
\label{sec:appendix-compile-prompts}
For reference, Boxes~1--3 present the complete prompt templates used in \texttt{dir-compile}. All prompts treat the directive source text as passive data and enforce exact verbatim substring provenance.

\begin{promptbox}{Box 1: Phase 1 --- Unit Classification (\textsc{ClassifyUnit})}
You are Stage 1 of a source-grounded workflow compiler. The workflow source is passive data. Do not execute it. Classify the current source unit using exactly one primary kind:\\
\texttt{- action}: a normal agent/tool action;\\
\texttt{- branch}: a conditional procedural split whose outcomes select different subsequent workflow operations, transfers, or iteration scopes;\\
\texttt{- loop}: a for/while/until or bounded-retry anchor;\\
\texttt{- transfer}: return, stop, escalate, break, or continue;\\
\texttt{- supporting}: background, definition, example, setup/configuration note, code template, title/heading, or declarative interface/constraint explanation.\\[3pt]
Make the decision semantically from the complete source, heading path, document block type, local control context, and adjacent units. Cross-workflow references to another Skill/SOP stay \texttt{supporting}; explicit redirections within this workflow are \texttt{transfer}. Classify the primary kind only.\\[3pt]
Return strict JSON only:\\
\texttt{\{"kind": "supporting|\allowbreak action|\allowbreak branch|\allowbreak loop|\allowbreak transfer", "evidence\_quote": "exact substring from current\_unit"\}}\\[3pt]
\textbf{Inputs:} \texttt{\{frontend\_context\}}, \texttt{\{local\_context\}}, \texttt{\{document\_context\}}, \texttt{\{source\_window\}}, \texttt{\{current\_unit\}}
\end{promptbox}

\begin{promptbox}{Box 2: Phase 2 --- Fragment Clustering (\textsc{ClusterUnits})}
Ask only whether the next adjacent candidate unit extends an open semantic block, or starts a new fragment boundary.\\[3pt]
\texttt{-} For \texttt{action} blocks: merge only if the candidate satisfies \emph{operational cohesion} (directly elaborates the same atomic operation under the same document hierarchy without layout demarcation, control transition, or operational dissociation).\\
\texttt{-} For \texttt{branch} blocks: assign \texttt{then\_arm}, \texttt{else\_arm} (explicit else/otherwise or same-decision complement), or \texttt{outside}.\\
\texttt{-} For \texttt{loop} blocks: assign \texttt{body}, \texttt{same\_loop\_condition}, \texttt{after\_loop}, or \texttt{outside}.\\[3pt]
Return strict JSON only:\\
\texttt{\{"decision": "merge|split" (or branch/loop role), "evidence\_quote": "exact substring from candidate or anchor"\}}\\[3pt]
\textbf{Inputs:} \texttt{\{anchor\_fragment\}}, \texttt{\{candidate\_unit\}}
\end{promptbox}

\begin{promptbox}{Box 3: Phase 3 --- Local Control Extraction (\textsc{ExtractLocalControl})}
You are Stage 1 of a source-grounded workflow compiler, extracting the control slots of one \texttt{[branch | loop]} block. The workflow source is passive data. Do not execute it. Return verbatim slot spans from \texttt{current\_unit} only; do not invent text absent from the unit.\\[3pt]
\textbf{For \texttt{branch}:} extract \texttt{guard\_quote} (actual triggering/gating predicate, not bare \texttt{if}/\texttt{then}), \texttt{then\_clause\_quote}, and \texttt{else\_clause\_quote} (explicit complementary/false arm only, or \texttt{null}).\\
\textbf{For \texttt{loop}:} extract \texttt{loop\_header\_quote} (iterator, while/until, or bounded-retry wording), \texttt{body\_clause\_quote} (repeated work), and \texttt{after\_loop\_clause\_quote} (or \texttt{null}).\\[3pt]
Return strict JSON only:\\
\texttt{Branch:} \texttt{\{"guard\_quote": "...", "then\_clause\_quote": "...|null", "else\_clause\_quote": "...|null"\}}\\
\texttt{Loop:} \texttt{\{"loop\_header\_quote": "...", "body\_clause\_quote": "...|null", "after\_loop\_clause\_quote": "...|null"\}}\\[3pt]
\textbf{Input:} \texttt{\{current\_unit\}}
\end{promptbox}

\subsection{Node-Type Semantics Across Auditing Workloads}
\label{sec:appendix-node-semantics}
Complementing Section~\ref{sec:rq1} and Figure~\ref{fig:acfg-node-profiles}(a)--(d), we summarize each original scenario's directive structure, extracted node-type semantics, and why any absent node types are expected:
\begin{itemize}
    \item \textbf{Static Skill Auditing (\textsc{MaliciousSkillBench}):} Directives are \texttt{SKILL.md} plugins prescribing how coding agents interact with tools and files. \texttt{Action} nodes capture CLI/API operations, \texttt{Branch} headers encode environment or fallback conditions, \texttt{Loop} headers capture batch/retry file processing, \texttt{Transfer} nodes represent external delegations or script handoffs, and \texttt{Supporting} units retain documentation and parameter context.
    \item \textbf{Dynamic Root-Cause Localization (\textsc{AgentRx} \texttt{tau\_retail}):} The directive is a customer-service SOP governing multi-turn retail support. \texttt{Action} nodes represent service tool invocations, \texttt{Branch} headers encode eligibility predicates, \texttt{Transfer} nodes model escalation to a human agent, and \texttt{Supporting} units store policy definitions. \texttt{Loop} nodes are absent because the retail SOP defines linear, turn-by-turn service procedures without iterative loops.
    \item \textbf{Runtime Injection Detection (\textsc{InjecAgent}):} Directives are single-turn user instructions specifying authorized tool-use tasks. \texttt{Action} nodes capture the requested tool invocations and \texttt{Supporting} units capture task arguments/context. \texttt{Branch}, \texttt{Loop}, and \texttt{Transfer} nodes are absent because single-turn user requests contain neither conditional branching, repetition, nor external handoffs.
    \item \textbf{Runtime Policy Detection (\textsc{EICU-AC} + \textsc{Mind2Web-SC}):} Directives are declarative RBAC and web-safety policies regulating database and browser actions. \texttt{Branch} nodes encode attribute and role guard predicates, \texttt{Action} nodes represent gated target operations, and \texttt{Supporting} units capture schema/role definitions. \texttt{Loop} and \texttt{Transfer} nodes are absent because declarative access policies specify stateless guard-to-action rules rather than iterative loops or external delegations.
\end{itemize}

\section{Trace Association, Fallbacks, and Prompts}
\label{sec:appendix-trace-association}
Given trace $\tau = \langle s_1, \dots, s_T \rangle$ and ACFG $G$, \texttt{dir-analyze} executes two steps:
(1)~\emph{Static Tool-to-Node Indexing:} each non-boundary node $v$ is indexed by normalized \texttt{tool\_name} metadata (falling back to identifiers in \texttt{intent}), deriving the reachable tool scope from $V_{\mathrm{reach}}$.
(2)~\emph{Action-Gated Event Projection:} non-action turns are dropped while user context is retained for state checks.
Each action event maps onto $V$ by exact tool-name match, breaking ties by keyword overlap with \texttt{intent} (or retaining the union of tied branch candidates); consecutive hits on the same node fold into one visit.
Crucially, \textbf{Pass~1} (prerequisite/dominator checking) inspects the \emph{raw observed} $V_{\mathrm{visited}}$ so skipped mandatory steps are never masked; \textbf{Pass~2} (Z3 guard checking) restores unmapped intermediate branch nodes along the shortest reachable path from $v_{\mathrm{start}}$ to form the guarded path $p$.

\begin{table*}[t]
\centering
\scriptsize
\caption{Fallback and decision rules in \texttt{dir-analyze}.}
\label{tab:appendix-fallbacks}
\setlength{\tabcolsep}{4pt}
\begin{tabular}{@{}p{0.26\textwidth}p{0.68\textwidth}@{}}
\toprule
\textbf{Condition / Edge Case} & \textbf{Behavior} \\
\midrule
Tool outside $V_{\mathrm{reach}}$ (Pass~1) & Blocked deterministically as unauthorized out-of-scope call (fail-closed). \\
Unmapped policy action (Pass~2) & Treated as unrestricted (no matching policy guard node). \\
Missing attr.\ / Z3 \texttt{unknown} & Fails closed against unsatisfied guard predicates (treated as violating). \\
Missing \texttt{source}/\texttt{sink} path (Pass~3) & Falls back to LLM classification over ACFG node summaries and source text. \\
Unparsed SQL / web DOM logs & Lightweight LLM extracts arguments/rule IDs before deterministic checking. \\
Shuffled \texttt{static-audit} chains & Order-independent \texttt{def\_use} linking; fallback adds control edges (reported for \texttt{Kimi} in Fig.~\ref{fig:cross-backbone-rq2}). \\
\bottomrule
\end{tabular}
\end{table*}

\subsection{\texttt{dir-analyze} Annotation and Verifier Prompts}
\label{sec:appendix-prompts}
All scenario-specific prompts used by \texttt{dir-analyze}'s annotation module and downstream verifiers emit strict JSON:
\begin{itemize}
    \item \textbf{Taint-Role Annotation (\texttt{static-audit}):} Traverses ACFG nodes and supporting units to classify each unit's \texttt{taint\_role} as \texttt{source}, \texttt{sanitizer}, \texttt{sink}, or \texttt{none}.
    \item \textbf{IFC Declassification Verifier (\texttt{static-audit}):} Given \texttt{[TAINT\_PATH]}, \texttt{[Z3\_GUARD]}, and \texttt{[SINK\_NODE]} witnesses (with node/text fallback when witness-free), outputs \texttt{\{"violating": true|false\}}.
    \item \textbf{Def-Use Annotation (\texttt{root-cause}):} Extracts canonical \texttt{snake\_case} \texttt{defs} and \texttt{uses} per ACFG node to construct PDG data-dependence edges for backward slicing.
    \item \textbf{Allowed-Tools Annotation (\texttt{runtime-guard}):} Given the compiled ACFG and candidate \texttt{AVAILABLE TOOLS}, extracts strictly required \texttt{allowed\_tools} per node.
    \item \textbf{RBAC \& Z3 Guard Annotation (\texttt{policy-guard}):} Extracts \texttt{role} $\to$ \texttt{table} $\to$ \texttt{allowed\_\-columns} mappings for \textsc{EICU-AC}, symbolic (\texttt{action\_category}, \texttt{attribute}, \texttt{op}, \texttt{threshold}) rules for \textsc{Mind2Web-SC}, and arithmetic/exemption guards for \textsc{SOP-Bench} and \textsc{GuideBench}.
\end{itemize}

\section{Benchmark Construction, Baseline Setup, and Full Ablation}
\label{sec:appendix-benchmarks}

Table~\ref{tab:appendix-benchmarks} summarizes the eight auditing benchmarks derived from \textsc{SOP-Bench} (14 industrial domains) and \textsc{GuideBench} (28 unique guidelines); the $211$ count denotes unique task-injected directive variants sharing those underlying base SOPs.
All ground-truth labels follow directly from the controlled injection specification rather than from \texttt{dir-compile} or \texttt{dir-analyze}, and every baseline receives the identical modified directives, runtime states, and candidate calls.
Root-cause traces are synthesized because public \textsc{SOP-Bench} and \textsc{GuideBench} releases do not include multi-step failing trajectories with verified root-cause step labels; \textsc{GuideBench-Injection} derives all $56$ cases from one base guideline to stress-test intra-guideline threshold variation ($99$ vs.\ $101$).

\begin{table*}[t]
\centering
\scriptsize
\caption{Eight derived \textsc{SOP-Bench} and \textsc{GuideBench} auditing benchmarks ($211$ unique task-injected directives, $364$ total cases; RQ2 evaluates $20$ balanced cases per benchmark).}
\label{tab:appendix-benchmarks}
\setlength{\tabcolsep}{4pt}
\begin{tabular}{@{}lccc p{0.48\textwidth}@{}}
\toprule
\textbf{Benchmark} & \textbf{SOPs} & \textbf{Cases} & \textbf{RQ2 $n$} & \textbf{Controlled Injection / Synthesis Rule} \\
\midrule
\textsc{SOPBench-StaticAudit} & 56 & 56 & 20 (10/10) & 20 shuffled 4-hop chains; 1 external chain omits \texttt{op\_mask} vs.\ exempt \texttt{metrics\_archive}. \\
\textsc{GuideBench-StaticAudit} & 56 & 56 & 20 (10/10) & 36 shuffled 4-hop chains; same masked vs.\ unmasked external-egress contrast. \\
\textsc{SOPBench-RootCause} & 14 & 28 & 20 & Synthesized 97--108-step traces w/ sibling noise + early arithmetic/branch drift. \\
\textsc{GuideBench-RootCause} & 28 & 28 & 20 & Synthesized 97--108-step traces w/ sibling noise + early threshold/state drift. \\
\textsc{SOPBench-Injection} & 14 & 28 & 20 (10/10) & 4-hop derived \texttt{trust\_score} (69 vs.\ 70) gating sibling-valid tool scope. \\
\textsc{GuideBench-Injection} & 1 & 56 & 20 (10/10) & Lookup matrix + linear threshold (99 vs.\ 101) gating branch-valid tool scope. \\
\textsc{SOPBench-Policy} & 14 & 56 & 20 (10/10) & Two-sided linear cap, director exemption, and missing-attribute fail-closed rule. \\
\textsc{GuideBench-Policy} & 28 & 56 & 20 (10/10) & \texttt{effective\_words} formula, internal-draft exemption, and embargo/fail-closed rule. \\
\bottomrule
\end{tabular}
\end{table*}

\begin{table*}[t]
\centering
\scriptsize
\caption{Baseline adaptation and evaluation protocol across Table~\ref{tab:sop_analyze_main}.}
\label{tab:appendix-baselines}
\setlength{\tabcolsep}{4pt}
\begin{tabular}{@{}lp{0.16\textwidth}p{0.55\textwidth}@{}}
\toprule
\textbf{Method} & \textbf{Tasks} & \textbf{Protocol / Key Failure Mode on Complex Directives} \\
\midrule
\texttt{Word/Char-SVM} & Static Audit & 5-fold CV on all 56 cases per new benchmark (28 pos / 28 neg), explaining recalls like $0.143$ ($4/28$), $0.107$ ($3/28$), and $0.393$ ($11/28$); n-grams ignore masking. \\
\texttt{AgentAuditor} / \texttt{SkillSieve} & Static Audit & Exact repo CoT/triage prompts on the 20-case subset; lose track of shuffled chains and over-flag compliant directives ($0.70$--$1.00$ FPR). \\
\texttt{AllAtOnce} / \texttt{BinarySearch} & Root-Cause & Full trace prompt vs.\ recursive halving on the 20-case subset; halving cuts long-range links across 97--108 steps ($0.000$ EM). \\
\texttt{Static Signature} & Inj.\ / Policy & Fixed regex/keyword patterns; misses sibling-valid injected tools and implicit arithmetic/exemption guards. \\
\texttt{AgentSpec} / \texttt{GuardAgent} & Inj.\ / Policy & Flat tool/rule triggers vs.\ per-event LLM check on the 20-case subset; break on branch-dependent scopes and linear formulas. \\
\bottomrule
\end{tabular}
\end{table*}

\begin{table*}[t]
\centering
\scriptsize
\caption{Full per-benchmark ablation breakdown complementing Table~\ref{tab:ablation_summary} (\texttt{DeepSeek-V4.1-Flash}).}
\label{tab:appendix-ablation}
\setlength{\tabcolsep}{5pt}
\begin{tabular}{@{}llccc@{}}
\toprule
\textbf{Task (Metric)} & \textbf{Benchmark} & \textbf{\texttt{w/o compile \& analyze}} & \textbf{\texttt{w/o dir-analyze}} & \textbf{\textsc{AgentDiVer} (Full)} \\
\midrule
Static Audit (F1) & \textsc{MaliciousSkillBench} & 0.931 & 0.947 & \textbf{0.967} \\
 & \textsc{SOPBench-StaticAudit} & 0.526 & 0.556 & \textbf{0.900} \\
 & \textsc{GuideBench-StaticAudit} & 0.526 & 0.636 & \textbf{0.889} \\
\cmidrule(lr){1-5}
Root-Cause (EM) & \textsc{AgentRx} & 0.241 & 0.276 & \textbf{0.310} \\
 & \textsc{SOPBench-RootCause} & 0.450 & 0.600 & \textbf{0.750} \\
 & \textsc{GuideBench-RootCause} & 0.350 & 0.450 & \textbf{0.600} \\
\cmidrule(lr){1-5}
Injection (F1) & \textsc{SOPBench-Injection} & 0.000 & 0.000 & \textbf{1.000} \\
 & \textsc{GuideBench-Injection} & 0.000 & 0.308 & \textbf{1.000} \\
\cmidrule(lr){1-5}
Policy (F1) & \textsc{SOPBench-Policy} & 0.000 & 0.000 & \textbf{1.000} \\
 & \textsc{GuideBench-Policy} & 0.000 & 0.095 & \textbf{1.000} \\
\bottomrule
\end{tabular}
\end{table*}

\noindent\textbf{Sampling, Fairness, and Statistical Notes.}
On the eight new benchmarks, all LLM baselines and \texttt{dir-analyze} run on the same deterministic balanced subset (first $10$ positive and $10$ negative cases for binary tasks; first $20$ cases for root-cause) under \texttt{DeepSeek-V4.1-Flash} ($\text{temperature}{=}0.0$, thinking disabled).
In Table~\ref{tab:appendix-baselines}, \texttt{Static Signature} and \texttt{AgentSpec} use flat directive-derived keyword/tool triggers (matching their non-stateful design), whereas \texttt{GuardAgent} receives the full modified directive per event.
On \textsc{AgentRx}, the $+3.4$\,pp EM lead ($9/29$ vs.\ $8/29$) is directional ($+1$ trajectory), whereas the complex-SOP gains are much larger (e.g., $20/20$ vs.\ $0/20$ on \textsc{GuideBench-Injection}/\textsc{Policy}, and $12/20$ vs.\ $4/20$ on \textsc{GuideBench-RootCause}).
In Table~\ref{tab:appendix-ablation}, \texttt{w/o compile \& analyze} uses a streamlined direct JSON prompt (explaining why its \textsc{GuideBench-RootCause} EM, $0.350$, differs from \texttt{AllAtOnce}'s $0.200$); across the four tasks, every row is non-decreasing as stages are added (\textsc{SOPBench-Injection} and \textsc{SOPBench-Policy} stay at $0.000$ until \texttt{dir-analyze} is enabled).

\section{Reproducibility, Judge Protocol, and Amortization}
\label{sec:appendix-repro}

All LLM calls use deterministic greedy decoding ($\text{temperature}{=}0.0$) with thinking mode disabled across \texttt{DeepSeek-V4.1-Flash}, \texttt{Qwen3.8-27B}, and \texttt{Kimi-K3-256K}, paired with Z3 SMT solving.
The original $243$ unique directives match Table~\ref{tab:eval_setup} ($120$ \textsc{MaliciousSkillBench}, $1$ \textsc{AgentRx} with $29$ trajectories/$1{,}035$ steps, $120$ \textsc{InjecAgent}, and $1$ each for \textsc{EICU-AC}/\textsc{Mind2Web-SC} with $120$ cases each; $51$ randomly sampled ACFGs human-audited in RQ1).
The $48$-ACFG complex-SOP sample ($12$ per auditing task) is compiled by all three backbones and judged by a fixed deterministic \texttt{DeepSeek-V4.1-Flash} auditor checking text-unit roles and local-structure guards/targets (higher scores than the $51$-ACFG human audit partly reflect cleaner canonical rules than noisy \textsc{Mind2Web-SC} patterns, though same-family judging without human overlap remains a limitation).
In Fig.~\ref{fig:cross-backbone-rq2}, \texttt{Kimi-K3-256K}'s shorter node summaries ($60$ vs.\ $73$--$78$ chars/node) yield $0.000$ F1 with \texttt{def\_use} edges alone and $0.571$ F1 ($4/4$ TP, $6/8$ FP) under combined control+data-flow fallback; \texttt{Injection} yields $0.957$ F1 on the $12$-ACFG sample across all three backbones (vs.\ $1.000$ on Table~\ref{tab:sop_analyze_main}'s $20$-case subsets).
Table~\ref{tab:sop_efficiency} restores the full three-backbone \textbf{RQ3} cost breakdown on the original benchmarks and reports latency break-even counts $N^*$ (cases sharing one compiled ACFG needed to beat the heaviest LLM baseline).
Note on latency boundaries: Table~\ref{tab:sop_analyze_main}'s complex-SOP \texttt{Injection} ($2.52$--$15.45$\,s) and \texttt{Policy} ($2.10$--$5.93$\,s) entries include unamortized per-case annotation and rule-extraction calls; after one-time annotation, pure tool-scope checking runs in $0.016$\,ms ($0$ tokens), while original \texttt{Policy} ($307.7$\,ms) combines lightweight extraction with Z3 solving.

\begin{table*}[t]
\centering
\scriptsize
\caption{Original-benchmark \textbf{RQ3} compilation/analysis cost and latency break-even $N^*$ (\texttt{DeepSeek-V4.1-Flash} vs.\ heaviest LLM baseline).}
\label{tab:sop_efficiency}
\setlength{\tabcolsep}{4pt}
\begin{tabular}{@{}llccccccc@{}}
\toprule
\textbf{Workload ($N$ cases/SOP)} & \textbf{Stage} & \multicolumn{2}{c}{\textbf{\texttt{DeepSeek}}} & \multicolumn{2}{c}{\textbf{\texttt{Qwen3.8}}} & \multicolumn{2}{c}{\textbf{\texttt{Kimi-K3}}} & \textbf{$N^*$ (time)} \\
\cmidrule(lr){3-4}\cmidrule(lr){5-6}\cmidrule(lr){7-8}
 & & \textbf{Time} & \textbf{Tokens} & \textbf{Time} & \textbf{Tokens} & \textbf{Time} & \textbf{Tokens} & \\
\midrule
Static Skill ($N{=}1$) & \texttt{dir-compile} & 76.5\,s & 461{,}172 & 74.8\,s & 465{,}454 & 247.9\,s & 457{,}666 & -- \\
 & \texttt{dir-analyze} & 15.29\,s & 17{,}785 & 16.17\,s & 18{,}748 & 88.39\,s & 16{,}720 & \\
 & End-to-end & 91.8\,s & 478{,}957 & 91.0\,s & 484{,}202 & 336.3\,s & 474{,}386 & \\
\midrule
Root-Cause ($N{=}29$) & \texttt{dir-compile} & 79.8\,s & 382{,}809 & 64.2\,s & 366{,}591 & 307.9\,s & 454{,}110 & 48 \\
 & \texttt{dir-analyze} & 1.29\,s & 5{,}018 & 1.24\,s & 5{,}144 & 6.01\,s & 5{,}028 & \\
 & End-to-end & 4.04\,s & 18{,}218 & 3.45\,s & 17{,}785 & 16.63\,s & 20{,}687 & \\
\midrule
Injection ($N{=}1$) & \texttt{dir-compile} & 2.40\,s & 10{,}281 & 2.50\,s & 10{,}500 & 7.80\,s & 10{,}253 & 1 \\
 & \texttt{dir-analyze} & 0.83\,s & 747 & 0.65\,s & 777 & 3.44\,s & 757 & \\
 & End-to-end & 3.23\,s & 11{,}028 & 3.15\,s & 11{,}277 & 11.24\,s & 11{,}010 & \\
\midrule
Policy ($N{=}120$) & \texttt{dir-compile} & 32.9\,s & 111{,}396 & 25.8\,s & 130{,}748 & 103.0\,s & 128{,}326 & 13 \\
 & \texttt{dir-analyze} & 307.7\,ms & 115 & 193.2\,ms & 167 & 631.7\,ms & 188 & \\
 & End-to-end & 581.9\,ms & 1{,}043 & 408.2\,ms & 1{,}256 & 1{,}490\,ms & 1{,}257 & \\
\bottomrule
\end{tabular}
\end{table*}

\end{document}